\documentclass[letterpaper, 10 pt, journal, twoside]{IEEEtran}

\IEEEoverridecommandlockouts       

\usepackage{cite}
\usepackage{amsmath,amssymb,amsfonts}
\usepackage{array}
\usepackage[caption=false,font=normalsize,labelfont=sf,textfont=sf]{subfig}
\usepackage{graphicx}
\usepackage{textcomp}
\usepackage{stfloats}
\usepackage{url}
\usepackage{hyperref}
\usepackage{verbatim}
\usepackage{hhline}
\usepackage{balance}
\usepackage{soul}
\usepackage{color}
\usepackage{enumitem}
\usepackage{algpseudocode}
\usepackage[ruled,linesnumbered]{algorithm2e}
\usepackage{makecell}
\usepackage{booktabs}
\newcommand{\R}{\mathbb{R}}
\newcommand{\e}{\varepsilon}

\allowdisplaybreaks

\newtheorem{theorem}{Theorem}
\newtheorem{remark}{Remark}
\newtheorem{proposition}{Proposition}
\newtheorem{lemma}{Lemma}
\newtheorem{corollary}{Corollary}
\newtheorem{example}{Example}
\begin{document}

\title{Sparsity-Promoting Redistributive Battery Cell Balancing via Model Predictive Control}

\author{Khoa V. H. Vu, Luke Nuculaj, Nghia Van Vo, Wanqun Yang, Tran T. A. Nghia and Jun Chen,~\IEEEmembership{Senior Member,~IEEE} 
\thanks{This work is supported in part by National Science Foundation through Award \#2237317. {\it J. Chen is the Corresponding author.}}
\thanks{Khoa V. H. Vu, Luke Nuculaj, Wanqun Yang and Jun Chen are with the Department of Electrical and Computer Engineering, Oakland University, Rochester, MI 48309, USA (email: \{khoavu,lukenuculaj,wanqunyang,junchen\}@oakland.edu). }
\thanks{Nghia Van Vo and Tran T. A. Nghia are with the Department of Mathematics and Statistics, Oakland University, Rochester, MI 48309, USA (email: \{nghiavo,nttran\}@oakland.edu). }
}

\maketitle

\begin{abstract}
This paper develops sparsity-promoting  model predictive control (MPC) for redistributive battery cell state-of-charge (SOC) balancing. Starting from a conventional minimum-time formulation, we introduce an $\ell_1$-regularized objective to promote balancing commands with fewer active links. We show that the exact regularized MPC still achieves exact balancing in finite time. For the cell-to-stack topology considered here, the maximum number of simultaneously inactive links under exact balancing equals the largest number of cells sharing the same capacity-weighted SOC deviation from the balanced state. If these deviations are pairwise distinct, at most one link can be inactive. To overcome this restriction, we introduce a relaxed balancing constraint that enlarges the feasible set while maintaining a prescribed bound on the residual SOC imbalance. The relaxed formulation yields a strictly smaller optimal regularized objective at every nonbalanced state with positive relaxation tolerance. We further show that persistent relaxation prevents exact finite-time balancing, while for homogeneous battery packs, vanishing tolerances guarantee convergence of the imbalance to zero. We derive two upper bounds on the time and MPC iterations required to achieve prescribed balancing accuracy: an explicit bound for geometrically decaying tolerances and a recursively computable bound for general vanishing tolerance sequences. Complementary lower bounds are also established.
\end{abstract}


\section{Introduction}



\IEEEPARstart{S}{eries-connected} lithium-ion battery packs require cell balancing because differences in cell characteristics and operating conditions lead to unequal states of charge. These imbalances limit the usable capacity of the pack, since individual cells may reach their charging or discharging limits before the others. Battery-balancing methods include passive approaches that dissipate excess charge and active approaches that redistribute energy among cells \cite{Cao2008,Daowd2011BalancingComparison,GallardoLozano2014ActiveMethods,Ashraf2024BalancingSchemes,Yuan2024ActiveEqualization}. Redistributive balancing transfers charge through power-electronic converters. Einhorn et al. \cite{Einhorn2011} demonstrated improvements in usable battery energy through active balancing and examined the benefits of using SOC and capacity information in the balancing strategy. Balancing performance depends jointly on the circuit topology, control objectives, and strategy used to coordinate charge transfer under current constraints \cite{Preindl2013,McCurlie2017,Feng2019EqualizationStrategies,Hua2020InconsistencyEqualization}.  

Balancing architectures have been studied through hierarchical designs, topology optimization, and graph-based analysis \cite{Zhang2017HierarchicalBalancing,Ouyang2018BalancingTopology,Chen2018GraphEqualization}. Complementary control approaches include optimization-based balancing of reconfigurable batteries and distributed multi-objective balancing \cite{Bouchhima2016ModelBasedBalancing,Zhang2017HierarchicalBalancing,Ouyang2018BalancingTopology,Chen2018GraphEqualization,VarelaBarreras2021ConsensusBalancing}. For reconfigurable packs, Irshayyid et al. \cite{Irshayyid2026RL} trained a reinforcement learning controller to select switch configurations from the cell SOCs and the current pack configuration. Danielson et al. \cite{Danielson2012} investigated battery-network balancing through constrained optimal control. Preindl et al. \cite{Preindl2013} developed a common modeling framework for several balancing topologies and introduced performance metrics based on the minimum time and energy required to achieve balance. Their formulation represents the SOC dynamics through an integrator model and a topology matrix, allowing the balancing problems to be expressed as linear programs. In particular, a weighted $\ell_1$-cost is used to model energy dissipation during charge transfer. Pinto et al. \cite{Pinto2016} further used convex optimization to evaluate balancing architectures and control objectives involving available capacity, energy losses, and temperature.

Model predictive control (MPC) provides a framework for updating control actions through repeated optimization while accounting for operational constraints \cite{Mayne2000}. Battery-balancing MPC has been developed for different objectives and equalization topologies \cite{Liu2017,Altaf2017,Pozzi2020,Preindl2018,Gong2020,Wang2022HierarchicalMPC}. Liu et al. \cite{Liu2017} used nonlinear MPC to study the trade-off between SOC imbalance and energy dissipated during balancing. Uppal et al. \cite{Uppal2023LossAwareNMPC} developed a nonlinear MPC strategy for balancing two adjacent cells through a bidirectional buck–boost converter, accounting for converter power losses in the control design. Altaf et al. \cite{Altaf2017} considered simultaneous thermal and SOC balancing in modular batteries, while Pozzi et al. \cite{Pozzi2020} developed a balancing-aware charging strategy based on an electrochemical model. MPC has also been used to coordinate high-voltage cell balancing with low-voltage battery charging \cite{Preindl2018}, including hierarchical MPC for simultaneous cell balancing and low-voltage bus regulation \cite{Gong2020}.

Driving-range improvement is another objective for battery balancing. Hoekstra et al. \cite{Hoekstra2020} developed a real-time MPC strategy for range maximization and examined the influence of uncertainty in future power demand. Using an equivalent-circuit model, Chen et al. \cite{Chen2024} studied voltage-reference tracking, maximization of the minimum cell voltage, and minimization of the voltage spread, demonstrating driving-range improvements under constant-current discharge and dynamic loads derived from the Federal Test Procedure (FTP) driving cycle. 
For the minimum-time objective considered in the present work, McCurlie et al. \cite{McCurlie2017} developed a minimum-time MPC strategy for bidirectional cell-to-stack balancing. Their approach repeatedly computes balancing commands from the updated SOC and was demonstrated through simulations and experiments with a microcontroller implementation. 

Although minimizing balancing time is an important objective, the minimum-time formulation does not explicitly discourage the simultaneous use of multiple balancing links. A complementary objective is to encourage commands with fewer nonzero components, thereby allowing some links to remain inactive during a sampling interval. The $\ell_1$-norm provides a convex surrogate for promoting sparse solutions, as demonstrated by the lasso and basis pursuit \cite{Tibshirani96,CDS1998}. In control, sparsity-promoting formulations have been developed for actuator allocation through lasso-MPC \cite{Gallieri2012LassoMPC,Gallieri2013TerminalLassoMPC,Hartley2013SpacecraftLassoMPC}, communication-efficient packetized predictive control \cite{Nagahara2014SparsePacketized}, and hands-off control that encourages intervals of zero input \cite{Nagahara2016MaximumHandsOff,Nagahara2016DiscreteHandsOff}. Related methods promote sparse feedback and communication structures \cite{Dorfler2014,LFJ2013}, select photovoltaic inverters for voltage regulation \cite{DallAnese2014}, and support distribution-network reconfiguration \cite{DallAnese2014-Smart}. These developments motivate promoting inactive balancing links through an $\ell_1$-regularized objective.

However, the effectiveness of a sparsity penalty depends on the constraints imposed on the balancing command. For the individual cell-to-stack topology considered here, the exact terminal-balancing equality restricts the scaled control variable to a one-dimensional affine set. Consequently, adding an $\ell_1$-penalty alone offers limited freedom to deactivate balancing links. This observation motivates replacing exact terminal balance by a prescribed bound on the residual SOC imbalance. A positive tolerance lifts the feasible set in the control space to full dimension, providing additional freedom for sparse commands while retaining a linear-programming formulation. The resulting relaxation also raises questions about whether exact balance remains attainable and how the tolerance schedule affects convergence and balancing time. 

This paper develops and analyzes exact and relaxed sparsity-promoting MPC formulations based on this model. The main findings of the paper can be summarized as follows. 
\begin{itemize}
\item First, we show that, for the redistributive topology considered here, the maximum number of links that can be simultaneously inactive under exact terminal balancing equals the largest multiplicity among the capacity-weighted deviations of the cell SOCs from the balanced SOC. In particular, when these deviations are pairwise distinct, every feasible exact-balancing command has at most one inactive link, regardless of the regularization weight.

\item Second, we develop linear-programming formulations that combine balancing time with a sparsity-promoting control penalty. Relaxing terminal balance provides additional freedom to deactivate links and strictly improves the optimal regularized objective at nonbalanced states with positive tolerance, although it may not reduce balancing time. 

\item Third, we establish finite-time exact balancing for
the exact formulation and characterize the loss of this
property under persistently positive relaxation. For
homogeneous packs, we prove convergence under vanishing
tolerances and derive both explicit and recursive upper
bounds, together with complementary lower bounds,
for approximate-balancing completion.

\item Finally, we evaluate the effects of regularization, tolerance decay, and pack size on balancing time and the time-averaged fraction of inactive links. Simulations with 20-, 40-, and 60-cell packs, including paired Monte Carlo comparisons, demonstrate how relaxation enables greater link inactivity and quantify the associated tradeoffs in balancing time and variability across initial states.
\end{itemize}

The remainder of the paper is organized as follows. Section~\ref{sec:minimum-time-mpc} presents the redistributive battery model, reviews the conventional minimum-time MPC formulation, derives its explicit solution in the homogeneous setting, and establishes the corresponding zero-order-hold implementation. Section~\ref{sec:exact-regularized-mpc} introduces sparsity-promoting MPC with exact terminal balancing, establishes finite-time balancing, and characterizes the restriction that the terminal equality imposes on link inactivity. Section~\ref{sec:relaxed-regularized-mpc} relaxes this equality, compares the exact and relaxed optimal objective values, and derives convergence guarantees and completion bounds for approximate balancing. Section~\ref{sec:numerical} presents numerical results illustrating the effects of pack size, initial SOC distributions, sparsity regularization, and relaxation. Section~\ref{sec:conclusion} concludes the paper.

\textit{Notation:}
For a vector $z\in\mathbb{R}^d$, where $d\in \mathbb{N}:=\{1,2,\ldots\}$, let $\|z\|_1:=\sum_{i=1}^d |z_i|$
and $\|z\|_\infty:=\max_{1\le i\le d}|z_i|$.
The vector $\mathbf{1}_d$ and the matrix $\mathbb{I}_d$ denote,
respectively, the all-ones vector in $\mathbb{R}^d$ and the
$d\times d$ identity matrix. Vector inequalities are understood
componentwise. For a matrix $A$, $\mathrm{ker}(A)$,
$\mathrm{range}(A)$, and $\mathrm{rank}(A)$ denote its kernel,
range, and rank, respectively, while $\mathrm{span}\{z\}$ denotes
the linear span of $z$. We use
$(a)_+:=\max\{a;\,0\}$ and $\lceil a\rceil$ for the positive part
and ceiling of a scalar $a$, respectively. The notation $\# M$ stands for the number of elements of a discrete set $M$.

\section{Battery Balancing Model and Conventional Minimum-Time MPC}\label{sec:minimum-time-mpc}
\subsection{Battery System Description}
We consider a redistributive balancing system consisting of $n$ series-connected battery cells and $m$ bidirectional balancing links. Following the modeling framework in \cite{McCurlie2017}, the state of charge (SOC) of the battery pack is represented by $x(t) = [x_1(t),\ldots,x_n(t)]\in \mathbb{R}^n$, where $x_i (t)$ denotes the normalized SOC of the $i$-th cell.

Let
\begin{equation*}
    Q_x := \mathrm{diag}(C_1,\ldots,C_n)
\end{equation*}
denote the diagonal matrix of cell capacities, where $C_1,\ldots, C_n>0$. Accordingly, $Q_x x(t) = \big[C_1 x_1 (t),\ldots, C_n x_n (t)\big]^\top$ represents the amount of charge stored in the individual battery cells.

Charge is redistributed through the $m$ balancing links. Let $u(t)\in \R^m$ denote the normalized balancing-current vector, and define
\begin{equation*}
    Q_u := \mathrm{diag}(I_{L_1},\ldots,I_{L_m}).
\end{equation*}
as the maximum admissible currents of the balancing links, with $I_{L_1},\ldots,I_{L_m}>0$. Thus, $Q_u u(t)$ gives the corresponding physical link currents flowing through the balancing links.

The transfer of charge between the cells and balancing links is
described by the topology matrix $T\in\mathbb{R}^{n\times m}$. We consider the bidirectional cell-to-stack (C2S) and stack-to-cell (S2C) multiple transformer topology used in \cite{McCurlie2017}. In this architecture, each battery cell is connected to the common battery stack through its own balancing links. Thus, charge can be transferred from an individual cell to the stack (C2S) or, in the reverse direction, from the stack to an individual cell (S2C). 

For this topology, one balancing link is associated with each cell,
so that $m=n$, and the topology matrix can be written as
\begin{equation}\label{eq:topology}
    T
    = \begin{bmatrix}
        \vspace{0.15cm}
        \dfrac{1}{n}-1 & \dfrac{1}{n} &\ldots & \dfrac{1}{n} \\

        \dfrac{1}{n} &\dfrac{1}{n}-1 &\ldots &\dfrac{1}{n}\\
        \vdots &\vdots &\ddots &\vdots\\
        \dfrac{1}{n} &\dfrac{1}{n} &\ldots &\dfrac{1}{n}-1
    \end{bmatrix}
    = \frac{1}{n}\mathbf{1}_n\mathbf{1}_n^{\mathsf T}-\mathbb{I}_n.
\end{equation}

Using these quantities, the continuous-time SOC dynamics are given by
\begin{equation*}
    Q_x\dot{x}(t)=TQ_u u(t),
    \label{eq:battery-dynamics}
\end{equation*}
or equivalently, 
\begin{equation}
    \dot{x}(t)=Bu(t)
    \quad\mbox{with}\quad 
    B:=Q_x^{-1}TQ_u.
    \label{eq:B-dynamics}
\end{equation}
At the final balancing time $\tau\ge 0$, the corresponding terminal SOC can be written as
\begin{equation}\label{eq:integrator-dynamic}
    x(\tau) = x(0) + B\int_0^\tau u(t)\, dt.
\end{equation}
The normalized balancing currents are constrained by
\begin{equation}
    -\mathbf{1}_n\le u(t)\le \mathbf{1}_n.
    \label{eq:input-bound}
\end{equation}
With the sign convention adopted here, a positive current corresponds
to transferring charge from a cell to the stack, whereas a negative
current corresponds to transferring charge from the stack to the cell.

An important consequence of the integrator dynamics in \eqref{eq:integrator-dynamic} is that the
search over time-varying balancing currents $u(t)$ can be reduced to a
constant-input representation. In particular, as shown in
\cite[Proposition~1]{Preindl2013}, if an admissible input trajectory $u(t)$,
$t\in[0,\tau]$, transfers the battery pack from $x(0)$ to a balanced
state at time $\tau$, then the constant input
\begin{equation*}
    \bar{u}
    :=
    \frac{1}{\tau}\int_0^\tau u(t)\,dt
\end{equation*}
is also admissible, as it satisfies the constraint \eqref{eq:input-bound}, and produces the same terminal state $x(\tau)$. Consequently,
the terminal SOC in \eqref{eq:integrator-dynamic} can be written as
\begin{equation}
    x(\tau)=x(0)+B\bar{u}\tau.
    \label{eq:constant-input-state}
\end{equation}

To characterize cell imbalance, define
\begin{equation}
    L :=
    \begin{bmatrix}
        1 & -1 & 0 & \cdots & 0 \\
        0 & 1 & -1 & \ddots & \vdots \\
        \vdots & \ddots & \ddots & \ddots & 0 \\
        0 & \cdots & 0 & 1 & -1
    \end{bmatrix}
    \in\mathbb{R}^{(n-1)\times n}.
    \label{eq:L-matrix}
\end{equation}
The battery pack is balanced precisely when all cell SOC are equal,
which is equivalent to $Lx=0$. Equivalently, exact balancing at time $\tau$ requires
\begin{equation}
    Lx(0)+LB\bar{u}\tau=0.
    \label{eq:exact-balance}
\end{equation}
The above model provides the basis for the minimum-time MPC formulation presented in the next subsection.

\subsection{Minimum-Time Model Predictive Control}\label{subsec:II-B}
We next recall the minimum-time balancing formulation of \cite{McCurlie2017} that serves as
the baseline for the developments in this paper. Let $T_s>0$ denote the sampling period and let
\begin{equation*}
x[k]:=x(kT_s), \qquad k=0,1,\ldots,
\end{equation*}
denote the SOC vector at the $k$-th sampling instant.

The objective is
to determine an admissible constant balancing input $\bar{u}$ and a
terminal time $\tau\ge 0$ such that the battery pack reaches an
exactly balanced state in minimum time. Using the constant-input
representation derived in \eqref{eq:exact-balance}, exact balancing at time $\tau$ requires
\begin{equation*}
    Lx[k]+LB\bar{u}\tau=0,\quad \text{and}\quad -\mathbf{1}_n\le \bar{u}\le \mathbf{1}_n.
\end{equation*}
To obtain a linear optimization problem, introduce the scaled control
variable
\begin{equation*}
    v:=\tau\bar{u},
\end{equation*}
under which the equality and inequality constraint become
\begin{equation}\label{eq:equality-constraint}
    Lx[k] + LB v =0,\quad \text{and}\quad -\tau \mathbf{1}_n\le v \le \tau \mathbf{1}_n.
\end{equation}

The exact minimum-time balancing problem at sampling instant $k$ is
therefore given by the linear program
\begin{subequations}
\label{prob:exact-mintime}
\begin{align}
    \tau_k
    :=
    \min_{\tau\ge 0,\,v\in \R^n}\quad
        & \tau
        \label{prob:exact-mintime-a}\\
    \text{s.t.}\quad
        & Lx[k]+LBv=0,
        \label{prob:exact-mintime-b}\\
        & -\tau \mathbf{1}_n\le v\le \tau\mathbf{1}_n.
        \label{prob:exact-mintime-c}
\end{align}
\end{subequations}

\subsection{Feasibility and Sampled Implementation}
\label{subsec:feasibility-sampled-implementation}
The feasible set defined via \eqref{prob:exact-mintime-b}--\eqref{prob:exact-mintime-c} is nonempty. Indeed, for the individual cell-to-stack topology matrix \eqref{eq:topology} considered in this paper, we have $m=n$ and $\mathrm{ker}(T)=\mathrm{span}\{\mathbf{1}_n\}$. This yields $\mathrm{rank}(T)=n-1$, and hence
\begin{equation*}
    \mathrm{rank}(B) = \mathrm{rank}(Q_x^{-1}TQ_u) =     \mathrm{rank}(T) = n-1,
\end{equation*}
where the second identity is due to the invertibility of $Q_x,Q_u$. Observe that $\mathbf{1}_n\notin \mathrm{range}(B)$, as otherwise, we would have $Q_x^{-1} T Q_u w =\mathbf{1}_n$ for some $w\in \mathbb{R}^n$. Multiplying both sides with $\mathbf{1}_n^\top Q_x$ gives $0 = \mathbf{1}_n^\top Q_x \mathbf{1}_n$, which is a contradiction. Since $\mathrm{ker}(L) = \mathrm{span}\{\mathbf{1}_n\}$, left-multiplying by $L$ does not lose the rank of $B$, i.e.,
\begin{equation}\label{eq:rankLB}
    \mathrm{rank}(LB)= \mathrm{rank}(B)=n-1.
\end{equation}
and hence the matrix $LB$ has full row rank. Thus the feasible set of \eqref{prob:exact-mintime} is nonempty, and since the objective function is bounded below by $0$, the problem \eqref{prob:exact-mintime} always admits an optimal solution. Let us denote an optimal solution by
$(\tau_k,v_k)$. Whenever
$\tau_k>0$, the corresponding constant normalized balancing
current is recovered as
\begin{equation*}
    \bar{u}[k]
    =
    \dfrac{v_k}{\tau_k}.
\end{equation*}
If $\tau_k=0$, then $v_k=0$ by \eqref{prob:exact-mintime-c} and $Lx[k]=0$ by \eqref{prob:exact-mintime-b}, i.e., the battery pack is already balanced and no further balancing action is required.

The optimization problem \eqref{prob:exact-mintime} is solved
repeatedly in a receding-horizon manner. Define
\begin{equation*}
    \alpha_k
    :=
    \min\left\{
        1;\,\frac{T_s}{\tau_k}
    \right\} \in (0,1],
\end{equation*}
under the convention that $\dfrac{T_s}{0}=+\infty$. The factor $\alpha_k$ determines how much of the optimized state
change $Bv_k$ is realized during the next sampling interval. If
$\tau_k>T_s$, the optimized balancing action requires more than one
sampling period, and only the fraction $T_s/\tau_k$ of $Bv_k$ is
applied before the problem is solved again. If $\tau_k\le T_s$, then
$\alpha_k=1$, so the entire optimized state change $Bv_k$ is realized
during the current sampling interval. This together with the terminal SOC \eqref{eq:integrator-dynamic} suggests us the update for the SOC vector as
\begin{equation}
    x[k+1] = x[k] + \alpha_k Bv_k.
    \label{eq:exact-mpc-update}
\end{equation}
This process is repeated until $Lx[k]=0$.

The exact minimum-time MPC formulation \eqref{prob:exact-mintime} and \eqref{eq:exact-mpc-update} will serve as the reference
model for the relaxed and sparsity-promoting formulations introduced
in Sections~\ref{sec:exact-regularized-mpc}~and~\ref{sec:relaxed-regularized-mpc}.

For general capacity and current matrices $Q_x$ and $Q_u$, each sampling problem~(\ref{prob:exact-mintime}) is a linear program in the $n+1$ variables $(\tau,v)$ and can be solved efficiently by standard LP solvers, for instance the dual revised simplex method implemented in HiGHS~\cite{huangfu2018highs}, which is available through SciPy~\cite{virtanen2020scipy} and is the solver used in our numerical experiments in Section~\ref{sec:numerical}. 

\subsection{Special Case of Homogeneous Packs}
\label{subsec:homogeneous-minimum-time}
Suppose all cells have capacity $C$ and all balancing links have maximum admissible current $I_L$, so that $Q_x = C\mathbb{I}_n$ and $Q_u = I_L\mathbb{I}_n$. In this case, the minimum balancing time and an optimal command of (\ref{prob:exact-mintime}) can be obtained explicitly. For convenience, define
\begin{equation*}
x_{\max}[k]:=\max_{1\le i\le n}x_i[k],\qquad x_{\min}[k] := \min_{1\le i\le n}x_i[k],
\end{equation*}
and
$x_{\mathrm{mean}}[k]:=\frac{1}{n}\sum_{i=1}^n x_i[k]$.

\begin{proposition}\label{prop:exact-tau}
If $Q_x = C\mathbb{I}_n$ and $Q_u = I_L \mathbb{I}_n$, then the optimal value of \eqref{prob:exact-mintime} is 
\begin{equation*}
    \tau_k = \dfrac{C}{2I_L}\big(x_{\rm max}[k] - x_{\rm min}[k]\big).
\end{equation*}
An optimal command is given by 
\begin{equation}\label{eq:optimal-vk}
    v_k = \dfrac{C}{I_L}\left(x[k]-\dfrac{x_{\rm max}[k]+x_{\rm min}[k]}{2}\mathbf{1}_n\right).
\end{equation}
\end{proposition}
\begin{IEEEproof}
Without loss of generality, suppose that $x_{\rm max}[k]-x_{\rm min}[k]>0$. 

{\bf Step 1:} {\em to obtain a lower bound for $\tau_k$.} Let $(v,\tau)$ be any feasible solution of \eqref{prob:exact-mintime}, and write
$v_{\rm mean}:=\frac1n\sum_{i=1}^n v_i$. By the definition of $T$ and $B=Q_x^{-1}T Q_u$, for each $i=1,\ldots,n$ we have
\begin{equation}\label{eq:Bv}
    (Bv)_i=\frac{I_L}{C}(Tv)_i= \frac{I_L}{C}(v_{\rm mean}-v_i).
\end{equation}
The equality constraint implies that $L(x[k]+Bv)=0$, i.e., $x[k]+Bv$ has equal entries.
Choose indices $p$ and $q$ satisfying $x_p[k]=x_{\max}[k]$ and
$x_q[k]=x_{\min}[k]$. Subtracting their terminal states and employing \eqref{eq:Bv} give
\[
\begin{aligned}
 0 &= \big(x[k]+Bv\big)_p - \big(x[k]+Bv\big)_q \\
 &= x_p[k]-x_q[k]+\frac{I_L}{C} \bigl[(v_{\rm mean}-v_p)-(v_{\rm mean}-v_q)\bigr]\\
 &=x_{\rm max}[k]-x_{\rm min}[k]-\frac{I_L}{C}(v_p-v_q).
\end{aligned}
\]
Hence
\begin{equation} \label{eq:inq-v}
 \frac{C}{I_L}\big(x_{\rm max}[k]-x_{\rm min}[k]\big)=v_p-v_q
 \leq |v_p|+|v_q|\leq 2\tau,
\end{equation}
where the last inequality uses the feasible bounds $|v_i|\leq\tau$.
Every feasible $\tau$ therefore satisfies
\begin{equation}
 \tau\geq\frac{C\big(x_{\rm max}[k]-x_{\rm min}[k]\big)}{2I_L} =: \widehat{\tau}.
 \label{eq:lower-bound}
\end{equation}

{\bf Step 2:} {\em to verify the attainment of the bound in \eqref{eq:lower-bound}.} Choose
\begin{equation}\label{eq:hat}
    \widehat v=\dfrac{C}{I_L}\left(x[k]-\dfrac{x_{\rm max}[k]+x_{\rm min}[k]}{2}\mathbf{1}_n\right),
\end{equation}
which is actually obtained when the ``equality'' in \eqref{eq:inq-v} are obtained. We just need to check that the pair $(\widehat{\tau}, \widehat{v})$ is feasible. Indeed, since every $x_i[k]$ lies between $x_{\rm min}[k]$ and $x_{\rm max}[k]$, we have
\[
\left|x_i[k]-\dfrac{x_{\rm max}[k]+x_{\rm min}[k]}{2}\right|\le 
\frac{x_{\rm max}[k]-x_{\rm min}[k]}{2},
\]
and hence
\[
 |\widehat v_i|\leq\frac{C\big(x_{\rm max}[k]-x_{\rm min}[k]\big)}{2I_L}=\widehat\tau.
\]
Thus the inequality constraints in \eqref{prob:exact-mintime-c} hold. Moreover,
\begin{equation}\label{eq:v-hat-mean}
 \widehat{v}_{\rm mean}=\frac{C}{I_L}\left(x_{\rm mean}[k]-\dfrac{x_{\rm max}[k]+x_{\rm min}[k]}{2}\right),
\end{equation}
and thus by \eqref{eq:Bv} and \eqref{eq:hat}--\eqref{eq:v-hat-mean}, for each $i\in \{1,\ldots,n\}$ it follows that
\begin{align*}
 \big(x[k]+B\widehat v\big)_i
 &=x[k]_i+\frac{I_L}{C}
       (\widehat{v}_{\rm mean}-\widehat v_i)\\
 &=x_i[k]+ \dfrac{I_L}{C}\cdot \dfrac{C}{I_L}\big(x_{\rm mean}[k] - x_i[k]\big)\\
 &=x_{\rm mean}[k].
\end{align*}
Consequently, $L(x[k]+B\widehat v)=0$, and
$(\widehat v,\widehat\tau)$ is feasible. The corresponding objective value at $(\widehat{\tau},\widehat{v})$ equals the
lower bound~\eqref{eq:lower-bound}, proving optimality and \eqref{eq:optimal-vk}.
\end{IEEEproof}

\section{Sparsity-Promoting MPC with Exact Terminal Balancing}\label{sec:exact-regularized-mpc}
Throughout Sections~\ref{sec:exact-regularized-mpc}~and~\ref{sec:relaxed-regularized-mpc}, the superscripts $\mathrm{ex}$ and
$\varepsilon$ distinguish quantities associated with the exact
and relaxed formulations, respectively.

\subsection{Exact Formulation and Finite-Time Balancing}
The minimum-time formulation in Section~\ref{sec:minimum-time-mpc} is designed to
minimize the balancing time, but it does not explicitly
discourage simultaneous use of multiple balancing links. Related control strategies use $\ell_1$-regularization to promote sparse actuator commands in over-actuated systems \cite{Gallieri2012LassoMPC} and sparsity-promoting regularization to select the photovoltaic inverters that participate in voltage regulation \cite{DallAnese2014}. In the battery-balancing setting, we similarly seek to limit the number of links that carry balancing current during a sampling interval. A link $i$ is active when its current command satisfies $\bar{u}_i\neq 0$.


Recall that the scaled control variable
satisfies $v = \tau \bar{u}$. 
Whenever $\tau>0$, multiplication by $\tau$
does not change the zero pattern of the vector. Hence, promoting sparsity
of the physical balancing-current vector $\bar{u}$ is equivalent to promoting sparsity of the optimization variable $v$, the latter of which can be done by augmenting the minimum-time objective with an $\ell_1$-regularization term on $v$.  The $\ell_1$-norm
\begin{equation*}
    \|v\|_1 := \sum_{i=1}^n |v_i|
\end{equation*}
is widely used as a {\em convex surrogate} for the number of nonzero components of a vector. Its sparsity-promoting effect is demonstrated by the Lasso in regression \cite{Tibshirani96} and basis pursuit in signal processing \cite{CDS1998}. In these formulations, $\ell_1$-regularization can drive some components exactly to zero while retaining a convex optimization problem. This motivates its use for encouraging sparse balancing commands, although the sparsity attained also depends on the feasible-set structure and the regularization parameter.

For a regularization parameter $\mu\geq0$, we consider the $\ell_1$-regularized
exact-balancing problem
\begin{subequations}
\label{prob:exact-regularized}
\begin{align}
    J_k^{\rm ex}
    :=
    \min_{\tau\ge 0,\,v\in \R^n}\quad
        & \tau+\mu\|v\|_1
        \label{prob:exact-regularized-a}\\
    \text{s.t.}\quad
        & Lx[k]+LBv=0,
        \label{prob:exact-regularized-b}\\
        & -\tau \mathbf{1}_n \le v \le \tau \mathbf{1}_n.
        \label{prob:exact-regularized-c}
\end{align}
\end{subequations}
Notably when $\mu=0$, problem~\eqref{prob:exact-regularized} reduces to the
minimum-time LP \eqref{prob:exact-mintime}. Since problem~\eqref{prob:exact-regularized} has the same nonempty feasible set as
\eqref{prob:exact-mintime} and it admits an equivalent linear-programming
formulation, it always has an optimal solution. We denote one such
solution by $(\tau_k^{\mathrm{ex}},v_k^{\mathrm{ex}})$. Similarly to \eqref{eq:exact-mpc-update}, at the end of each sampling instant, the SOC vector is updated by 
\begin{equation}\label{eq:update-regularized}
    x[k+1] = x[k] + \alpha_k^{\rm ex} Bv_{k}^{\rm ex},
\end{equation}
in which $\alpha_k^{\rm ex} := \min\left\{1;\, \dfrac{T_s}{\tau_k^{\rm ex}}\right\}$. Again, the convention is that $\dfrac{T_s}{0} = +\infty$. 

\begin{theorem}\label{theo:regularized-finite-time}
The exact sparsity-promoting MPC \eqref{prob:exact-regularized}--\eqref{eq:update-regularized} reaches exact balance in finite time.
\end{theorem}
\begin{IEEEproof}
For $b\in\mathbb{R}^{n-1}$, define the {\em optimal-value} function
\begin{equation*}
    V(b):=
    \min_{\tau\geq 0,\,v\in\mathbb{R}^n}\left\{\tau+\mu\|v\|_1 \mid b+LBv=0,\,\|v\|_{\infty}\leq\tau\mathbf{1}_n\right\}.
\end{equation*}
In particular, $V(Lx[k]) = J_k^{\mathrm{ex}}$ for every $k=0,1,\ldots$ 

We first observe that $V$ is {\em positively homogeneous}, in the sense that $V(\gamma b)=\gamma V(b)$ for any $\gamma>0$. If $\tau_k^{\mathrm{ex}}\leq T_s$ for some iteration $k$, then $\alpha_k^{\mathrm{ex}}=1$, and the exact-balancing constraint \eqref{prob:exact-regularized-b} gives
\[
    Lx[k+1]=  Lx[k]+LBv_k^{\mathrm{ex}} =0.
\]
Hence exact balancing is attained in finite time.

Otherwise, let us suppose that $\tau_k^{\mathrm{ex}}>T_s$ for every finite $k$. Then $\alpha_k^{\mathrm{ex}}=T_s/\tau_k^{\mathrm{ex}}$, and therefore the positive homogeneity of $V$ together with \eqref{eq:update-regularized} yields
\begin{equation}\label{eq:recursion-prop1}
\begin{aligned}
    J_{k+1}^{\rm ex} = V\big(Lx[k+1]\big) &= V\big(Lx[k]+\alpha_k^{\mathrm{ex}}LBv_k^{\mathrm{ex}}\big)\\
    &= V\big(Lx[k] - \alpha_k^{\rm ex} Lx[k]\big)    \\
    &= V\left(\Big(1-\dfrac{T_s}{\tau_k^{\rm ex}}\Big)Lx[k]\right)\\
    &= \Big(1-\dfrac{T_s}{\tau_k^{\rm ex}}\Big)V\big(Lx[k]\big) \\
    &= J_k^{\rm ex} - \dfrac{T_s}{\tau_k^{\rm ex}} J_k^{\rm ex},
\end{aligned}
\end{equation}
where we used
$Lx[k]+LBv_k^{\mathrm{ex}}=0$. Since
$J_k^{\mathrm{ex}}
=\tau_k^{\mathrm{ex}}
+\mu\|v_k^{\mathrm{ex}}\|_1
\geq\tau_k^{\mathrm{ex}}$,
we obtain from \eqref{eq:recursion-prop1} the decrease estimate
\begin{equation*}
    J_{k+1}^{\mathrm{ex}}\leq    J_k^{\mathrm{ex}}-T_s.
\end{equation*}
Repeated
application of the above estimate would give
\[
    J_N^{\mathrm{ex}}
    \leq
    J_0^{\mathrm{ex}}-NT_s
\]
for every $N\geq 1$. Choosing $N$ sufficiently large would make the
right-hand side negative, contradicting
$J_N^{\mathrm{ex}}\geq 0$. Hence there exists a finite index $K$ such
that $\tau_K^{\mathrm{ex}}\leq T_s$. As shown above, this yields exact-balancing in finite time.
\end{IEEEproof}

\subsection{Sparsity Limitation under Exact Balancing}\label{subsec:III-B}

At each sampling instant, the exact-balancing constraint also determines the maximum number of links that can be simultaneously inactive, independently of the regularization weight.

\begin{proposition}[Sharp sparsity bound under exact balancing]\label{prop:exact-sparsity-bound}
At a fixed sampling instant $k$, define
\begin{equation}\label{eq:dk}
    x_{\mathrm{bal}}[k]:=\frac{\sum_{i=1}^{n}C_i x_i[k]}{\sum_{i=1}^{n}C_i} \quad\mbox{and}\quad 
    d_i[k] := C_i\bigl(x_i[k]-x_{\mathrm{bal}}[k]\bigr).
\end{equation}
Let $m_k$ be the {\em largest multiplicity} among
$d_1[k],\ldots,d_n[k]$, that is,
\begin{equation*}
    m_k := \max_{a\in\mathbb{R}}
    \#\{i\in\{1,\ldots,n\}|\, d_i[k]=a\}.
\end{equation*}
Then every feasible command $v$ of \eqref{prob:exact-regularized} has at most $m_k$ zero components, and some feasible command has exactly $m_k$ zero components. In particular, if $d_1[k],\ldots,d_n[k]$ are pairwise distinct, then every feasible command has at most one zero component, regardless of the regularization weight $\mu\geq 0$.
\end{proposition}

\begin{IEEEproof}
Fix $k$ and suppress the index $k$. Since
$\ker(L)=\mathrm{span}\{\mathbf{1}_n\}$, the exact-balancing
constraint $L(x+Bv)=0$ holds if and only if
$x+Bv=c\mathbf{1}_n$ for some $c\in\mathbb{R}$.
Multiplying this equality by $\mathbf{1}_n^\top Q_x$ and using
$Q_xB=TQ_u$ and $\mathbf{1}_n^\top T=0$ gives
\begin{equation*}
    c = \frac{\mathbf{1}_n^\top Q_x x}
             {\mathbf{1}_n^\top Q_x\mathbf{1}_n}
      = \frac{\sum_{i=1}^{n}C_i x_i}{\sum_{i=1}^{n}C_i}=x_{\mathrm{bal}}.
\end{equation*}
Thus, with $d:=Q_x(x-x_{\mathrm{bal}}\mathbf{1}_n)$ and
$w:=Q_uv$, the identity $x+Bv=c\mathbf{1}_n$ yields
\begin{equation*}
    0 = Q_x \big(Bv + x - x_{\mathrm{bal}}\mathbf{1}_n\big) = T Q_u v + Q_x \big(x- x_{\mathrm{bal}}\mathbf{1}_n\big),
\end{equation*}
and hence $Tw = -d$.

By the definition of $x_{\mathrm{bal}}$, we have
$\mathbf{1}_n^\top d=0$. Since
$T=\frac{1}{n}\mathbf{1}_n\mathbf{1}_n^\top-\mathbb{I}_n$, it follows
that $Td=-d$ and $\ker(T)=\mathrm{span}\{\mathbf{1}_n\}$.
Hence all solutions of $Tw=-d$ have the form
$$
    w=d+\theta\mathbf{1}_n,\quad \text{with}\quad \theta\in\mathbb{R}.
$$
Using $w=Q_u v$ and $Q_u=\mathrm{diag}(I_{L_1},\ldots,I_{L_n})$, we obtain
\begin{equation}\label{eq:v-from-d}
    v_i = \frac{d_i+\theta}{I_{L_i}},
    \qquad i=1,\ldots,n.
\end{equation}
Since $I_{L_i}>0$, the zero components of $v$ are precisely
those indexed by $i$ for which $d_i=-\theta$. Their number is
therefore at most $m_k$.

To attain the bound, choose a value $a$ that occurs $m_k$ times among $d_1,\ldots,d_n$ and set $\theta=-a$. The resulting command $v$, obtained from \eqref{eq:v-from-d}, satisfies exact terminal balancing and has exactly $m_k$
zero components. Taking $\tau=\|v\|_\infty$ also satisfies the box constraint $-\tau\mathbf{1}_n\leq v\leq\tau\mathbf{1}_n$,
so the pair $(\tau,v)$ is feasible. When the $d_i$ are pairwise
distinct, $m_k=1$, which gives the stated special case.
\end{IEEEproof}

\begin{remark}
Recall that when $\tau>0$, the current command $\bar{u}=v/\tau$
has the same zero pattern as $v$. Thus, $m_k$ is also the maximum number of balancing links that can be simultaneously inactive. When all cell capacities are equal, $d_i[k]=d_j[k]$ if and only if $x_i[k]=x_j[k]$. In this case, $m_k$ is simply the largest number of cells sharing the same SOC at sampling instant $k$.
\end{remark}

\section{Sparsity-Promoting MPC with Relaxed Terminal Balancing}\label{sec:relaxed-regularized-mpc}

\subsection{Relaxation of the Terminal-Balancing Constraint}

Proposition~\ref{prop:exact-sparsity-bound} shows that exact terminal balancing permits at most $m_k$ links to be inactive simultaneously, regardless of the regularization weight. When the deviations $d_i[k]$ in \eqref{eq:dk} are pairwise distinct, this limit is one link. To allow more links to remain inactive, we relax the terminal-balancing equality.

Specifically, for a prescribed tolerance $\varepsilon_k\geq 0$,
we replace exact terminal balancing by
\begin{equation}\label{eq:relax-constraint}
    \|Lx[k]+LBv\|_1\leq\varepsilon_k.
\end{equation}
This relaxed constraint still preserves the balancing objective in an inexact sense. Indeed, by the triangle inequality, at the terminal time $\tau$, for $1\le i< j \le n$,
\begin{align*}
    &\big|x_i(\tau) - x_j(\tau)\big|\\
    &\le \big|x_i(\tau) - x_{i+1}(\tau) +\ldots+ x_{j-1}(\tau) - x_j(\tau)\big|\\
    &\le \big|x_i(\tau) - x_{i+1}(\tau)\big| + \ldots + \big|x_{j-1}(\tau) - x_j(\tau)\big|\\
    &\le \big\|Lx(\tau)\|_1 \le \varepsilon_k,
\end{align*}
i.e., the SOC of any two cells differ by at
most $\varepsilon_k$, independently of the number of cells as well as their relative positions in
the battery string. 

At the same time, for $\varepsilon_k>0$, the relaxed
terminal constraint \eqref{eq:relax-constraint} defines a full-dimensional region
in the control space. Indeed, every command satisfying
exact terminal balance satisfies the relaxed inequality
strictly and therefore has a neighborhood of commands
that also satisfy it. This enlargement provides additional
freedom for the $\ell_1$ penalty to promote inactive links
while retaining the prescribed bound on residual imbalance.

We therefore consider the relaxed sparsity-promoting problem
\begin{subequations}
\label{prob:relaxed-regularized}
\begin{align}
    J_k^{\varepsilon}
    :=
    \min_{\tau\geq0,\,v\in\mathbb{R}^n}\quad
        & \tau+\mu\|v\|_1
        \label{prob:relaxed-regularized-a}\\
    \mathrm{s.t.}\quad
        & \|Lx[k]+LBv\|_{1}\le\varepsilon_k,
        \label{prob:relaxed-regularized-b}\\
        & -\tau\mathbf{1}_n\le v\le\tau\mathbf{1}_n.
        \label{prob:relaxed-regularized-c}
\end{align}
\end{subequations}
Although the $\ell_1$-norm appears in both the objective and the relaxed balancing constraint, the two terms serve different purposes. The term $\|Lx[k]+LBv\|_1$ measures the aggregate residual imbalance among the cells, whereas $\|v\|_1$ regularizes the balancing command and promotes sparsity in the use of the balancing links. Thus, the former controls the accuracy of balancing, while the latter controls the structure of the balancing action.

Problem~\eqref{prob:relaxed-regularized} contains several important
special cases. When $\varepsilon_k=0$, it reduces to the exact
sparsity-promoting problem \eqref{prob:exact-regularized}. When $\mu=0$, it becomes the
relaxed minimum-time MPC problem. Finally, setting both
$\varepsilon_k=0$ and $\mu=0$ recovers the conventional minimum-time
MPC formulation \eqref{prob:exact-mintime} in Section~\ref{sec:minimum-time-mpc}.

Let $(\tau_k^{\varepsilon},v_k^{\varepsilon})$ be an optimal solution
of \eqref{prob:relaxed-regularized}, and define
\begin{equation*}
    \alpha_k^{\varepsilon}:=\min\left\{1;\,\frac{T_s}{\tau_k^{\varepsilon}}\right\},
\end{equation*}
with the convention $\dfrac{T_s}{0}=+\infty$. The SOC vector is then updated
according to
\begin{equation}
    x[k+1]=x[k]+\alpha_k^{\varepsilon}Bv_k^{\varepsilon},
    \label{eq:relaxed-state-update}
\end{equation}
until exact-balancing, or a desirable state is reached. 


\subsection{Performance and Convergence Analysis}
We first compare the optimal regularized objective values of the exact and relaxed problems at the same sampling instant.

\begin{proposition}\label{prop:strict-improvement}
For every $\mu\geq 0$ and $\varepsilon_k\geq 0$, the optimal values
of the relaxed problem~\eqref{prob:relaxed-regularized} and the exact problem~\eqref{prob:exact-regularized} satisfy
\begin{equation}
    J_k^{\varepsilon}\leq J_k^{\mathrm{ex}}.
    \label{eq:objective-comparison}
\end{equation}
\end{proposition}

\begin{IEEEproof}
Every feasible pair for \eqref{prob:exact-regularized} satisfies the constraints of \eqref{prob:relaxed-regularized} for
$\varepsilon_k\geq 0$. The two problems minimize the same objective, so the stated inequality follows.
\end{IEEEproof}

\begin{remark}
\label{rem:objective-equality}
{\em At a nonbalanced state, $\varepsilon_k>0$ is equivalent to}
\begin{equation}\label{eq:strict-improvemence}
J_k^{\varepsilon} <J_k^{\mathrm{ex}}. 
\end{equation}

Indeed, for $\varepsilon_k=0$ the two
feasible sets coincide. For $\varepsilon_k>0$, let
$b_k:=\|Lx[k]\|_1>0$ and
$\gamma_k:=\max\{0;\,1-\varepsilon_k/b_k\}<1$.
If $(\tau_k^{\mathrm{ex}},v_k^{\mathrm{ex}})$ solves \eqref{prob:exact-regularized}, multiplying
both variables by $\gamma_k$ preserves the box constraint and gives
\begin{equation*}
    \|Lx[k]+LB(\gamma_k v_k^{\mathrm{ex}})\|_1
      =(1-\gamma_k)b_k\leq\varepsilon_k.
\end{equation*}
Moreover, $J_k^{\mathrm{ex}}>0$, since a zero objective would force
$\tau=0$ and hence $v=0$, contradicting $b_k>0$. Thus
$J_k^{\varepsilon}\leq\gamma_k J_k^{\mathrm{ex}}<J_k^{\mathrm{ex}}$.
At a balanced state, $(0,0)$ is optimal for both problems, so both
values are zero for every $\varepsilon_k\geq 0$.
\end{remark}
\vspace*{0.15cm}

When $\mu=0$, the objective equals $\tau$, so
$\tau_k^{\varepsilon}<\tau_k^{\mathrm{ex}}$ at every nonbalanced
state with $\varepsilon_k>0$. When $\mu>0$, a decrease in
$\|v\|_1$ can compensate for an increase in $\tau$. The following
example exhibits $J_k^{\varepsilon}<J_k^{\mathrm{ex}}$ together with
$\tau_k^{\varepsilon}>\tau_k^{\mathrm{ex}}$.

\begin{example}\rm 
Consider $n=3$ with $Q_x=\mathrm{diag}(4,2,4)$ and $Q_u=\mathrm{diag}(3,3,\frac12)$. For the topology matrix $T$ in \eqref{eq:topology}, $B=Q_x^{-1}TQ_u$ gives \begin{equation*} 
\begin{aligned}
    LB &= 
    \begin{pmatrix}
    1 & -1 & 0 \\ 0 & 1 & -1
    \end{pmatrix} \begin{pmatrix}
    -\frac{1}{2} & \frac{1}{4} & \frac{1}{24} \\[1mm]
    \frac{1}{2} & -1 & \frac{1}{12} \\[1mm] 
    \frac{1}{4} & \frac{1}{4} & -\frac{1}{12}
    \end{pmatrix}\\
    &=\begin{pmatrix} -1 & \frac{5}{4} & -\frac{1}{24}\\[1mm] \frac{1}{4} & -\frac{5}{4} & \frac{1}{6} \end{pmatrix}.
\end{aligned}
\end{equation*}
Let 
\begin{equation*} 
    x[k]= \begin{pmatrix} 0 & \frac{3}{4} & \frac{1}{4} \end{pmatrix}^\top, \qquad \mu=3, \qquad \varepsilon_k=10^{-2}. 
\end{equation*}
For the exact problem, an optimal solution is \begin{equation}\label{eq:exam-exact} 
    v_k^{\rm ex} = \begin{pmatrix} -\frac{1}{3} & \frac{1}{3} & 0 \end{pmatrix}^\top, \qquad \tau_k^{\rm ex}=\frac13, \qquad J_k^{\rm ex}=\frac73,
\end{equation}
while for the relaxed problem, an optimal solution is \begin{equation}\label{eq:exam-relaxed}
    v_k^\varepsilon = \begin{pmatrix} -\frac{8}{25} & \frac{42}{125} & 0 \end{pmatrix}^\top, \qquad \tau_k^\varepsilon=\frac{42}{125}, \qquad J_k^\varepsilon=\frac{288}{125}. 
\end{equation}
Indeed, 
$$
    Lx[k]+LBv_k^{\rm ex}=0 \,\, \text{ and }\,\,\|Lx[k]+LBv_k^\varepsilon\|_1=1/100=\varepsilon_k.
$$
Optimality of both solutions can be verified using 
\begin{equation*}
    p= \begin{pmatrix} -\frac{44}{15}\\[1mm] \frac4{15} \end{pmatrix}, \qquad q:=-(LB)^\top p= \begin{pmatrix} -3\\4\\-\frac16 \end{pmatrix}. 
\end{equation*}
Writing $q=(0,1,0)^\top+(-3,3,-\frac16)^\top$, for every pair $(\tau,v)$ satisfying $\tau\ge 0$ and $-\tau \mathbf{1}_n\le v\le \tau \mathbf{1}_n$, we have
\begin{align*}
q^\top v &\le v_2 + \Big(-3v_1 +3v_2 -\frac{1}{6}v_3\Big) \le \tau+3\|v\|_1. 
\end{align*} 
Hence, for each $(\tau,v)$ admissible for the exact problem, 
$$
    \tau+3\|v\|_1\ge q^\top v = -p^\top LBv =   p^\top Lx[k]=7/3,
$$
while for every relaxed-feasible pair $(\tau,v)$,
\begin{align*} 
    \tau+3\|v\|_1 \ge q^\top v &= -p^\top LBv \\
    &= p^\top Lx[k]-p^\top (Lx[k] + LBv) \\
    &\ge 7/3-\|p\|_\infty\, \big\|Lx[k]+LBv\big\|_1 \\
    &\ge 7/3 - \|p\|_{\infty}\, \varepsilon_k=288/125. 
\end{align*} 
The displayed solutions in \eqref{eq:exam-exact}--\eqref{eq:exam-relaxed} are admissible and attain these bounds, and are therefore optimal. Consequently, \begin{equation*} J_k^\varepsilon=\frac{288}{125} < \frac73=J_k^{\rm ex}, \quad\text{whereas}\quad \tau_k^\varepsilon=\frac{42}{125} > \frac13=\tau_k^{\rm ex}. \end{equation*} 
\end{example}
\vspace*{0.2cm}

Theorem~\ref{theo:regularized-finite-time} establishes that the exact sparsity-promoting MPC attains exact balancing in finite time. It is therefore natural to ask whether this finite-time property is preserved after replacing the exact balancing constraint \eqref{prob:exact-regularized-b} by the relaxed condition \eqref{prob:relaxed-regularized-b}. Although Remark~\ref{rem:objective-equality} shows that the relaxation with $\varepsilon_k>0$ strictly improves the optimal regularized objective at each nonbalanced state, the following result reveals a fundamental difference in the resulting closed-loop behavior: if a strictly positive relaxation tolerance is maintained at every finite iteration, then exact balancing can no longer be attained at any sampling instant.

\begin{theorem}
\label{thm:infinite}
Assume that $Lx[0]\neq 0$ and $\varepsilon_k>0$ for $k=0,1,\ldots$ Then under the update rule \eqref{eq:relaxed-state-update},
\begin{equation}\label{eq:nobalance}
Lx[k]\neq 0 \quad \text{for every finite }\, k.
\end{equation}
\end{theorem}

\begin{IEEEproof}
We show that one relaxed MPC step cannot reach exact balance when
the current state is not already balanced, i.e., $Lx[k+1]\neq 0$ whenever $Lx[k]\neq 0$. Together with $Lx[0] \neq 0$, by induction we shall have \eqref{eq:nobalance}.

Indeed, fix an iteration \(k\) and assume that $Lx[k]\neq 0$. We claim that exact balancing cannot be attained at the next sampling instant, i.e.,
$$L\big(x[k] + \alpha_k^{\e}Bv^{\varepsilon}_k\big)\neq 0.$$
If \(\tau_k^\varepsilon=0\), then the box constraint in
\eqref{prob:relaxed-regularized-c} forces $v_k^\varepsilon=0$. Hence the state does not move. Since \(Lx[k]\neq 0\), exact balance is not reached during this step.

Now suppose that $\tau_k^\varepsilon>0$. Assume, for contradiction, that 
\begin{equation}
\label{exact-at-s}
    L\bigl(x[k]+\alpha_k^{\e}Bv_k^\varepsilon\bigr)=0.
\end{equation}
Consider the scaled pair $\bigl(\alpha_k^{\e} v_k^\varepsilon,\alpha_k^{\e}\tau_k^\varepsilon\bigr)$. By \eqref{exact-at-s},
\begin{equation}\label{eq:thm1-eq}
Lx[k]+LB(\alpha_k^{\e}v_k^\varepsilon) = L\bigl(x[k]+\alpha_k^{\e}Bv_k^\varepsilon\bigr) = 0.
\end{equation}
Also, since the relaxed optimizer pair $(v_k^{\varepsilon},\tau_k^{\varepsilon})$ satisfies $\big|(v_k^\varepsilon)_i\big|\le \tau_k^\varepsilon$ for every $i\in \{1,\ldots,n\}$,
we obtain
\begin{equation}\label{eq:thm1-ineq}
\big|\alpha_k^{\e}(v_k^\varepsilon)_i\big| \le \alpha_k^{\e}\tau_k^\varepsilon \qquad \text{for every }i.
\end{equation}
Thus by \eqref{eq:thm1-eq}--\eqref{eq:thm1-ineq}, the pair $\bigl(\alpha_k^{\e}v_k^\varepsilon,\alpha_k^{\e}\tau_k^\varepsilon\bigr)$
is feasible for the exact regularized problem \eqref{prob:exact-regularized}. By optimality of
\(\big(v_k^{\rm ex},\tau_k^{\rm ex}\big)\) and the fact that $0<\alpha_k^{\e} \le 1$, we have 
\[
\begin{aligned}
J_k^{\rm ex}=\tau_k^{\rm ex} + \mu \|v_k^{\rm ex}\|_1 &\le \alpha_k^{\e}\tau_k^\varepsilon + \mu \|\alpha_k^{\e}v_k^{\varepsilon}\|_1 \\
&= \alpha_k^{\e}\big(\tau_k^{\e} + \mu \|v_k^{\e}\|_1\big)\\ 
&\le \tau^{\varepsilon}_k +\mu \|v_k^{\varepsilon}\|_1= J_k^{\e}.
\end{aligned}
\]
But Remark~\ref{rem:objective-equality} gives $J_k^\varepsilon<J_k^{\rm ex}$,
which is a contradiction.

Hence, whenever \(Lx[k]\neq 0\), the \(k\)-th relaxed MPC step cannot
reach exact balance at its endpoint. Starting from \(Lx[0]\neq 0\), we may now conclude that \eqref{eq:nobalance} holds.
\end{IEEEproof}
\vspace*{0.5cm}

Theorem~\ref{thm:infinite} shows that, when a strictly positive relaxation tolerance $\varepsilon_k$ is maintained at every finite iteration, the relaxed MPC scheme cannot attain exact balance in finite steps. This naturally motivates considering approximate balancing instead. For a prescribed tolerance $0<\eta< \|Lx[0]\|_1$, we say that the battery pack is $\eta$-balanced at sampling instant $k$ if
\begin{equation*}
    \|Lx[k]\|_1\leq \eta.
\end{equation*}
We next quantify the number of MPC iterations and the sampling time required for the relaxed sparsity-promoting scheme \eqref{prob:relaxed-regularized}--\eqref{eq:relaxed-state-update} to enter this region. Accordingly, define the first $\eta$-balanced index by
\begin{equation}\label{eq:Neta}
    N_\eta:=\min\big\{k\geq 0\mid \|Lx[k]\|_1\leq\eta\big\},
\end{equation}
and the corresponding balancing time by
\begin{equation}\label{eq:Teta}
    T_\eta := N_{\eta} T_s.
\end{equation}

For the remainder of this subsection, we consider the homogeneous setting of Proposition~\ref{prop:exact-tau}, namely $Q_x=C\mathbb{I}_n$ and $Q_u=I_L \mathbb{I}_n$. 

We now derive lower and upper bounds on the number of sampling
intervals required to achieve $\eta$-balancing.
For each $k=0,1,\ldots$, define the $k$-th SOC spread as
$$\Delta_k:=x_{\max}[k]-x_{\min}[k].$$

\begin{lemma}
\label{lem:spread-upper}
Every optimal solution of the relaxed problem \eqref{prob:relaxed-regularized}
satisfies
\begin{equation}
\label{eq:tau-spread-upper}
\tau_k^\varepsilon\leq\frac{C}{I_L}\Delta_k.
\end{equation}
Moreover, under the update rule \eqref{eq:relaxed-state-update},
\begin{align}
\label{eq:spread-monotonicity}
\Delta_{k+1}&\leq\Delta_k,\\
\label{eq:spread-residual}
\Delta_{k+1}&\leq(1-\alpha_k^\varepsilon)\Delta_k
          +\alpha_k^\varepsilon\varepsilon_k.
\end{align}
In particular, $\Delta_k\leq\Delta_0$ for all $k\geq0$.
\end{lemma}

\begin{IEEEproof}
Fix $k$ and suppress the iteration indices and superscripts.
Write $a:=x_{\min}[k]$, $b:=x_{\max}[k]$,
$\Delta:=b-a$, and $\kappa:=I_L/C$. For an optimal
pair $(\tau,v)$, set $s_i:=x_i-\kappa v_i$. Since
$LB=-\kappa L$, feasibility of $v$ implies that
\begin{equation*}
\sum_{i=1}^{n-1}|s_i-s_{i+1}| = \|Ls\|_1 = \|Lx - \kappa Lv\|_1 = \|Lx + LBv\|_1 \leq\varepsilon.
\end{equation*}

We first show that $s_i\in[a,b]$ for every $i$.
The claim is immediate when $\Delta=0$, since $(\tau,v)=(0,0)$
is optimal. Suppose $\Delta>0$. Let $\widehat s_i$
be the Euclidean projection of $s_i$ onto the interval $[a,b]$, and set
$\widehat v_i :=(x_i-\widehat s_i)/\kappa$.
Projection onto a closed convex set is Lipschitz continuous with constant $1$, and $x_i\in[a,b]$; hence
\begin{align*}
\sum_{i=1}^{n-1}|\widehat s_i-\widehat s_{i+1}|
&\leq\sum_{i=1}^{n-1}|s_i-s_{i+1}| \le \varepsilon, \text{ and}\\
|\widehat v_i|&\leq|v_i|\quad(i=1,\ldots,n).
\end{align*}
It follows that $(\|\widehat v\|_\infty,\widehat v)$
is feasible. At optimality, $\tau=\|v\|_\infty$.

If $\mu>0$ and there exists some $s_i\notin[a,b]$, then
$\|\widehat v\|_1<\|v\|_1$. The pair $(\|\widehat v\|_\infty,\widehat v)$ then strictly reduces the
objective of \eqref{prob:relaxed-regularized}, a contradiction to the optimality of $(\tau,v)$. Thus when $\mu>0$, necessarily $s_i\in [a,b]$ for each $i$.

For $\mu=0$, the exact minimum-time command is also relaxed-feasible. By Proposition~\ref{prop:exact-tau}, we have $\tau\leq (b-a)/(2\kappa)$. Choose $p,q$ such that $x_p=b$ and $x_q=a$. Then
\begin{equation*}
s_p\geq b-\kappa\tau\geq b-\dfrac{b-a}{2}>a,
\qquad
s_q\leq a+\kappa\tau\leq a + \dfrac{b-a}{2}<b.
\end{equation*}
If some $s_i>b$, then the sequence of entries
$\{s_1,\ldots,s_n\}$ has an adjacent pair crossing $b$, because
$s_q<b$. Likewise, if some $s_i<a$, an adjacent pair crosses
$a$, because $s_p>a$. In either case, projection $\widehat{s}\mapsto s$ strictly reduces
the adjacent-difference sum:
\begin{equation*}
\|L\widehat s\|_1<\|Ls\|_1\leq\varepsilon.
\end{equation*}
Consequently,
\begin{equation*}
    \|Lx+LB\widehat{v}\|_1 = \|L\widehat{s}\|_1  < \varepsilon.
\end{equation*}
By continuity, for some $\beta\in(0,1)$
sufficiently close to $1$, the pair $(\beta\|\widehat v\|_\infty,
\beta\widehat v)$ remains feasible for the relaxed problem. The corresponding objective value is strictly less than
$\tau$, again a contradiction. Thus $s_i\in[a,b]$ for all
$\mu\geq0$.

Consequently,
\begin{equation*}
\tau=\|v\|_\infty
=\frac1\kappa\,\max_{i\in \{1,\ldots,n\}}|x_i-s_i|
\leq\frac\Delta\kappa,
\end{equation*}
which proves \eqref{eq:tau-spread-upper}. 

Furthermore, by \eqref{eq:Bv}
and \eqref{eq:relaxed-state-update},
\begin{equation*}
x[k+1]=(1-\alpha_k^\varepsilon)x[k]
+\alpha_k^\varepsilon s
+\alpha_k^\varepsilon\kappa\, v_{\mathrm{mean}}\mathbf{1}_n.
\end{equation*}
This leads to 
\begin{equation*}
\begin{aligned}
    x_{\rm max}[k+1]&\le \max_{i\in \{1,\ldots,n\}} \big[(1-\alpha_k^{\e})x_i[k] + \alpha_k^{\e}s_i\big] + \alpha_k^{\e}\kappa\, v_{\rm mean}\\
    &\le (1-\alpha_k^{\e})x_{\rm max}[k] + \alpha_k^{\e}s_{\rm max} + \alpha_k^{\e}\kappa\, v_{\rm mean}.
\end{aligned}
\end{equation*}
Similarly, one gets 
\begin{equation*}
     x_{\rm min}[k+1] \ge (1-\alpha_k^{\e})x_{\rm min}[k] + \alpha_k^{\e}s_{\rm min} + \alpha_k^{\e}\kappa\, v_{\rm mean},
\end{equation*}
and thus 
\begin{equation}\label{eq:Delta_k+1}
\begin{aligned}
    \Delta_{k+1} &\le (1-\alpha_k^{\e})\Delta_k + \alpha_k^{\e}(s_{\rm max} - s_{\rm min}) \\
    &\le (1-\alpha_k^{\e})\Delta_k + \alpha_k^{\e}\Delta_k = \Delta_k,
\end{aligned}
\end{equation}
yielding
\eqref{eq:spread-monotonicity}. 

Finally, \eqref{eq:spread-residual} follows from \eqref{eq:Delta_k+1} and the estimate 
\begin{equation*}
    s_{\rm max} - s_{\rm min} \le \|Ls\|_1 \le \varepsilon.
\end{equation*}
\end{IEEEproof}

We now bound the first sampling index at which the pack reaches the
prescribed balancing accuracy. The link-current limits give a lower
bound for every tolerance schedule. Geometric decay of the tolerance
also gives an explicit upper bound.

\begin{theorem}[Bounds for $\eta$-balancing]
\label{thm:balancing-bounds}
Suppose $Q_x=C\mathbb{I}_n$ and $Q_u=I_L \mathbb{I}_n$. Let
$0<\eta<\|Lx[0]\|_1$ and set $h:=I_LT_s/C$.
For the relaxed MPC scheme \eqref{prob:relaxed-regularized}--\eqref{eq:relaxed-state-update}, the following bounds hold.

(i) \emph{Lower bound.}
For any nonnegative tolerance sequence, whenever the target is reached,
\begin{equation}
\label{eq:balancing-lower}
 N_\eta\geq
 \left\lceil\frac{1}{2h}
 \max\left\{(\Delta_0-\eta)_+;\,
       \frac{(\|Lx[0]\|_1-\eta)_+}{n-1}\right\}\right\rceil .
\end{equation}

(ii) \emph{Upper bound.}
Suppose $\varepsilon_k=\varepsilon_0\rho^k$, where
$\varepsilon_0>0$ and $0<\rho<1$.
Choose $0<\delta\leq\eta$ with $\delta<h$ and let
\begin{equation}\label{eq:Kdelta}
  K_\delta := \left\lceil
     \frac{\bigl(\ln(\varepsilon_0/\delta)\bigr)_+}{\ln(1/\rho)}
  \right\rceil ,
\end{equation}
which is the smallest index $k \ge 0$ such that $\varepsilon_k \le \delta$. Then $N_\eta$ is finite and satisfies
\begin{equation}
\label{eq:balancing-geometric}
 N_\eta\leq K_\delta+1+
 \max\left\{0;\,
 \left\lceil\frac{\Delta_0-h+\varepsilon_{K_\delta}/(1-\rho)}{h}
 \right\rceil\right\}.
\end{equation}
The corresponding bounds on $T_\eta=N_\eta T_s$ follow by multiplying
each bound by $T_s$.
\end{theorem}

\begin{IEEEproof}
(i) Write $N=N_\eta$ and choose $p,q$ such that
$x_p[0]-x_q[0]=\Delta_0$. In the homogeneous model, \eqref{eq:Bv} and \eqref{eq:relaxed-state-update}
give, for any $i,j$,
\begin{equation*}
 (x_i[k+1]-x_j[k+1])-(x_i[k]-x_j[k])
 =-\frac{I_L}{C}\alpha_k^{\varepsilon}
      ((v_k^{\varepsilon})_i-(v_k^{\varepsilon})_j).
\end{equation*}
The box constraint and the sampling rule imply
$\alpha_k^{\varepsilon}|(v_k^{\varepsilon})_i|
 \leq\alpha_k^{\varepsilon}\tau_k^{\varepsilon}
 =\min\{T_s;\,\tau_k^{\varepsilon}\}\leq T_s$,
also when $\tau_k^{\varepsilon}=0$. Thus each pairwise SOC difference
changes by at most $2h$ per step. Since
$|x_p[N]-x_q[N]|\leq\|Lx[N]\|_1\leq\eta$, summation yields
\begin{equation}
 \Delta_0\leq\eta+2hN.
 \label{eq:spread-change-bound}
\end{equation}
Applying the same step estimate to the $n-1$ adjacent differences
and using the triangle inequality gives
\begin{equation}
 \|Lx[0]\|_1\leq\|Lx[N]\|_1+2(n-1)hN
                \leq\eta+2(n-1)hN.
 \label{eq:imbalance-change-bound}
\end{equation}
Taking the larger lower bound and using $N\in\mathbb{N}$ proves
\eqref{eq:balancing-lower}.

(ii) Whenever $\Delta_k>0$, \eqref{eq:tau-spread-upper} gives
\begin{equation}
 \alpha_k^{\varepsilon}\geq\min\{1,h/\Delta_k\}.
 \label{eq:sampling-fraction-bound}
\end{equation}
For $k\geq K_\delta$, we have $\varepsilon_k\leq\delta\leq\eta$.
If $\alpha_k^{\varepsilon}=1$, feasibility gives
$\|Lx[k+1]\|_1\leq\varepsilon_k\leq\eta$.
Otherwise, \eqref{eq:sampling-fraction-bound} implies
$\Delta_k>h>\varepsilon_k$. Using \eqref{eq:spread-residual}, we obtain
\begin{equation*}
 \Delta_{k+1}
 \leq\Delta_k-\frac{h}{\Delta_k}(\Delta_k-\varepsilon_k)
 \leq\Delta_k-h+\varepsilon_k .
\end{equation*}
Let $j$ be the nonnegative integer given by the maximum in
\eqref{eq:balancing-geometric}. If any of the first $j$ updates
starting at $K_\delta$ applies the full command, the target is
reached by $K_\delta+j$. Otherwise, summing these estimates and
using $\Delta_{K_\delta}\leq\Delta_0$ from \eqref{eq:spread-monotonicity} gives
\begin{equation*}
 \Delta_{K_\delta+j}
 \leq\Delta_0-jh+\frac{\varepsilon_{K_\delta}}{1-\rho}\leq h .
\end{equation*}
By \eqref{eq:tau-spread-upper} the next update applies the full command, so the target is
reached by $K_\delta+j+1$.
\end{IEEEproof}

\begin{remark}[General tolerance sequence]
\label{rem:general-tolerance}
For any
$\varepsilon_k \downarrow 0$, take $h$ and $\delta$ as in Theorem~\ref{thm:balancing-bounds}(ii)
and let $K_\delta := \min\{k \ge 0|\, \varepsilon_k \le \delta\}$, which
is finite since $\varepsilon_k \downarrow 0$ and reduces to \eqref{eq:Kdelta} for geometric tolerances. After $K_\delta$, each update with
$\alpha_k^{\varepsilon}<1$ reduces the spread by at least
$h-\delta>0$. Thus
\begin{equation*}
 N_\eta\leq K_\delta+1+
     \left\lceil\frac{(\Delta_0-h)_+}{h-\delta}\right\rceil .
\end{equation*}
\end{remark}

A scalar recursion gives an alternative upper bound for any vanishing
tolerance sequence. Subsection~\ref{subsec:relaxed-validation} compares this estimate with \eqref{eq:balancing-geometric} for geometric schedules.

\begin{corollary}[Recursive upper bound]
\label{cor:recursive-balancing}
Under the homogeneous model above, let $\varepsilon_k\downarrow 0$
and $0<\eta<\|Lx[0]\|_1$. Set $d_0=\Delta_0$ and define
\begin{equation}
\label{eq:spread-recursion}
 d_{k+1}:=
 \begin{cases}
 d_k-\min\{1;\,h/d_k\}(d_k-\varepsilon_k)_+, & d_k>0,\\
 0, & d_k=0 .
 \end{cases}
\end{equation}
Then $\Delta_k\leq d_k$ for every $k$. The index
$k_*:=\min\{k\geq 0|\, d_k\leq h,\ \varepsilon_k\leq\eta\}$
is finite, and
\begin{equation}
 N_\eta\leq k_*+1 .
 \label{eq:balancing-recursive}
\end{equation}
\end{corollary}

\begin{IEEEproof}
For fixed $\varepsilon\geq 0$, denote the right-hand side of
\eqref{eq:spread-recursion} by $F_{\varepsilon}(d)$.
Equations \eqref{eq:spread-monotonicity}--\eqref{eq:spread-residual} and \eqref{eq:sampling-fraction-bound} give
$\Delta_{k+1}\leq F_{\varepsilon_k}(\Delta_k)$.
The map $F_{\varepsilon}$ is nondecreasing. It equals $d$ for
$d\leq\varepsilon$, equals $\varepsilon$ for
$\varepsilon<d\leq h$, and equals $d-h+h\varepsilon/d$ for
$d>\max\{h;\,\varepsilon\}$. The branches agree at their endpoints,
and the last branch has derivative $1-h\varepsilon/d^2>0$.
Induction from $d_0=\Delta_0$ now gives $\Delta_k\leq d_k$.

Choose $K$ so that $\varepsilon_k\leq\min\{\eta;\,h/2\}$ for all
$k\geq K$. Whenever $k\geq K$ and $d_k>h$, the recursion yields
$d_{k+1}\leq d_k-h+\varepsilon_k\leq d_k-h/2$.
Thus $d_k\leq h$ after finitely many steps and $k_*$ is finite.
At $k_*$, \eqref{eq:tau-spread-upper} gives $\tau_{k_*}^{\varepsilon}\leq T_s$.
The full update therefore yields
$\|Lx[k_*+1]\|_1\leq\varepsilon_{k_*}\leq\eta$, proving
\eqref{eq:balancing-recursive}.
\end{IEEEproof}


\section{Numerical Results}\label{sec:numerical}

This section first evaluates the relaxed formulation against
its theoretical performance guarantees, and then examines
the effects of regularization, terminal-constraint relaxation,
and pack size on sampled completion time and the time-averaged
fraction of inactive balancing links.

\subsection{Simulation Setup and Performance Measures}
We consider the homogeneous battery model with $Q_x=C \mathbb{I}_n$, $Q_u=I_L \mathbb{I}_n$, and the topology in \eqref{eq:topology}. Each cell has capacity $C=8\,\mathrm{Ah}=28{,}800\,\mathrm{A\,s}$, the maximum link current is $I_L=3.5\,\mathrm{A}$, and the sampling period is $T_s=180\,\mathrm{s}$. Three pack sizes, $n\in\{20,40,60\}$, are examined. For each size, one reproducible initial state is constructed from independent samples $y_i$ drawn from a $\operatorname{Beta}(2,7)$ distribution. Specifically, with $$z_i = \dfrac{y_i-\min_j y_j}{\max_j y_j-\min_j y_j}$$ and $\bar z=\frac{1}{n}\sum_i z_i$, the entries $0.60+0.30(z_i-\bar z)$ are randomly permuted to obtain $x[0]$. Thus, all packs have mean SOC $0.60$ and initial spread $\Delta_0:= x_{\rm max}[0] - x_{\rm min}[0]=0.30$. The resulting skewed profiles contain many relatively low-SOC cells and a smaller upper tail. Each ordered initial vector is held fixed across all controller comparisons; the vectors for different dimensions are generated separately.

To compare regularization across dimensions, we introduce $\lambda:=n\mu$, so that the objective is $\tau+(\lambda/n)\|v\|_1$. Four reference controllers are considered: 
\begin{itemize}
\item E0, the exact formulation with $\lambda=0$; 
\item E1, the exact formulation with $\lambda=3$; 
\item R0, the relaxed formulation with $\lambda=0$; 
\item R1, the relaxed formulation with $\lambda=3$. 
\end{itemize}
The exact and relaxed controllers solve \eqref{prob:exact-regularized} and \eqref{prob:relaxed-regularized}, respectively. Each relaxed controller uses
\begin{equation}
 \varepsilon_k=\varepsilon_0\rho^k,
 \qquad \varepsilon_0=0.5\|Lx[0]\|_1,
 \qquad \rho\in\{0.8,0.5,0.2\},
 \label{eq:num_schedule}
\end{equation}
in which $\varepsilon_0$ is chosen to ensure that the zero command $v=0$ is infeasible at the initial MPC step. 

The four-controller and dimension comparisons in Subsections~\ref{subsec:4controller}~and~\ref{subsec:dimension} use $\rho=0.5$. Both $\lambda$ and $\rho$ remain fixed within each trajectory. In addition to the reference comparisons, we evaluate $\lambda\in\{0,0.1,0.3,1,3,10,30\}$ for every dimension, with all three decay factors for the relaxed formulation. This gives 21 exact and 63 relaxed trajectories.

All controllers employ the discrete update $x[k+1]=x[k]+\alpha_k Bv_k$, with applied command $u_{\mathrm{app}}[k]:=\alpha_k v_k/T_s$ over one complete sampling period. The state is evaluated only at sampling instants, and the same target $\eta=10^{-3}$ is used in every experiment. We define the completion index and sampled completion time by
\begin{equation}
 \begin{aligned}
 N_\eta&:=\min\{k\geq0|\,\|Lx[k]\|_1\leq\eta\},\\
 T_\eta&:=N_\eta T_s.
 \end{aligned}
 \label{eq:num_sampled_completion}
\end{equation}
Once the target is detected at $N_\eta$, no further balancing command is applied. All $N_\eta$ preceding commands are included for their full sampling periods. Thus, the reported completion times are integer multiples of three minutes. The target guarantees a difference of at most $0.1$ percentage point between any two cell SOC at the accepted sampling instant. The measured completion time $T_\eta$ is distinct from the per-step optimization variable $\tau_k$.

For the inactivity measure, define
\begin{equation}
 s_k:=\frac{1}{n}\#\bigl\{i\in \{1,\ldots,n\} : |(u_{\mathrm{app}}[k])_i|\leq\delta_u\bigr\},
 \quad \delta_u=10^{-6}.
 \label{eq:num_inactive_fraction}
\end{equation}
Proposition~\ref{prop:exact-sparsity-bound} bounds the number of exactly zero commands at each sampling instant, whereas \eqref{eq:num_inactive_fraction} also counts commands whose magnitudes fall below the reporting threshold. The threshold corresponds to a physical current magnitude of $3.5\,\mu\mathrm{A}$. The time-averaged inactive-link percentage is
\begin{equation}
 P_{\mathrm{inact}}:=\frac{100}{N_\eta}\sum_{k=0}^{N_\eta-1}s_k.
 \label{eq:num_time_average}
\end{equation}
All applied intervals receive equal weight because they have the same duration $T_s$. This measure counts all $n$ balancing links and includes fully idle intervals. It does not represent the percentage of links that are permanently unused, and it should not be interpreted directly as an energy-saving measure.

The optimization problems are implemented as scaled linear programs using $h=(I_L/C)\tau$ and $w=(I_L/C)v$. They are solved with the HiGHS dual-simplex method ~\cite{huangfu2018highs} through SciPy~\cite{virtanen2020scipy}, with presolve enabled and primal and dual feasibility tolerances of $10^{-9}$. Raw optimizer commands are applied without thresholding; $\delta_u$ is used only when reporting inactivity. 

\subsection{Numerical Validation of the Relaxed Formulation}
\label{subsec:relaxed-validation}
\begin{figure*}[t]
\centering
\includegraphics[width=\textwidth]{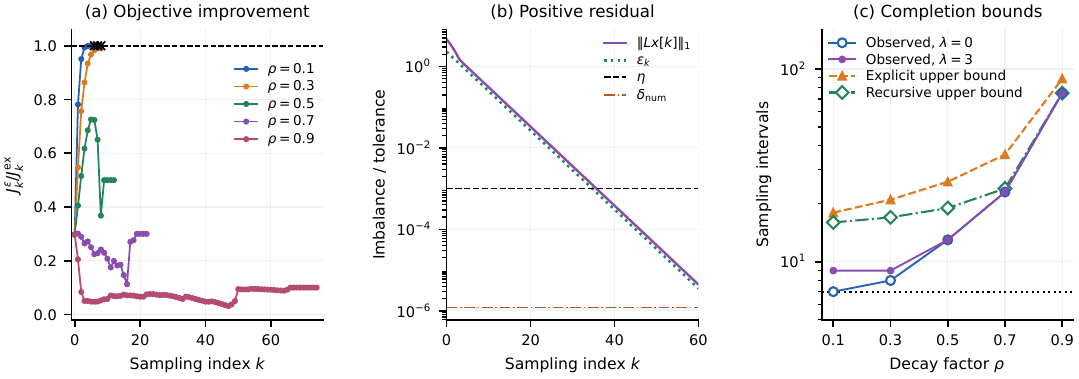}
\caption{Relaxed-controller validation for $n=60$, $\Delta_0=0.30$,
$T_s=180\,\mathrm{s}$, and $\eta=10^{-3}$, with
$\varepsilon_k=0.5\|Lx[0]\|_1\rho^k$ and fixed parameters within
each run. Panels (a) and (c) use $\rho\in\{0.1,0.3,0.5,0.7,0.9\}$.
(a) Same-state objective ratios with fixed $\lambda=3$;
the dashed line denotes equality. Black crosses flag comparisons
failing either $\varepsilon_k\ge\delta_{\mathrm{num}}$ or
$(I_L/C)(J_k^{\mathrm{ex}}-J_k^\varepsilon)>
(1+\lambda)\delta_{\mathrm{num}}$, where
$\delta_{\mathrm{num}}=10(2n\times10^{-9})=1.2\times10^{-6}$
is a heuristic resolution diagnostic based on the LP feasibility
tolerance, not a certified error bound.
(b) A separate 60-update continuation with fixed $\lambda=3$,
$\rho=0.8$; horizontal lines show $\eta$ and $\delta_{\mathrm{num}}$.
(c) Observed indices with fixed $\lambda=0$ or $3$, upper bound \eqref{eq:balancing-geometric}
with fixed $\delta=\eta$, and recursive upper bound \eqref{eq:balancing-recursive}
Each upper-bound curve applies to both regularization weights;
the black dotted line shows the lower bound of seven intervals
from \eqref{eq:balancing-lower} Panels (b)--(c) use logarithmic ordinates.
Lines connect sampled or evaluated values; coincident curves overlap.}
\label{fig:relaxed-validation}
\end{figure*}

We first examine \eqref{prob:relaxed-regularized} against \eqref{eq:strict-improvemence}, \eqref{eq:nobalance}, and the completion bounds \eqref{eq:balancing-geometric}, \eqref{eq:balancing-recursive}, and \eqref{eq:balancing-lower}. The 60-cell reference pack retains $\Delta_0=0.30$,
$T_s=180\,\mathrm{s}$, $\eta=10^{-3}$, and
$\varepsilon_k=0.5\|Lx[0]\|_1\rho^k$.
Figures~\ref{fig:relaxed-validation}(a) and (c) use the same
five decay factors, $\rho\in\{0.1,0.3,0.5,0.7,0.9\}$.
Each trajectory fixes both $\lambda$ and $\rho$, with $\mu=\lambda/60$.
Panel (a) uses $\lambda=3$ ($\mu=0.05$), while panel (c)
also includes $\lambda=0$. Panel (b) retains a separate
continuation with fixed $\lambda=3$ and $\rho=0.8$.

\noindent\emph{1) Objective improvement:}
Figure~\ref{fig:relaxed-validation}(a) shows the ratio $J_k^\varepsilon/J_k^{\mathrm{ex}}$.
All five curves start at approximately $0.2973$ because the initial
state and tolerance are identical. For rapidly decreasing tolerances,
the ratio approaches unity, indicating a smaller objective improvement.
All 129 computed ratios are below one, consistent with \eqref{eq:strict-improvemence};
126 comparisons pass the numerical-resolution diagnostic in the caption.
The three flagged comparisons occur at $k=6,7,8$ for $\rho=0.1$
and are not treated as resolved numerical evidence of strictness.

\noindent\emph{2) Positive residual:}
To illustrate \eqref{eq:nobalance}, the separate run with fixed $\lambda=3$ and
$\rho=0.8$ is continued for 60 updates, as shown in
Fig.~\ref{fig:relaxed-validation}(b).
The prescribed target is first reached at $N_\eta=36$, or
$T_\eta=108$ minutes, but $\|Lx[60]\|_1\simeq4.4091\times10^{-6}$
remains positive and above the numerical-resolution diagnostic.
It illustrates the distinction between
approximate and exact balance, consistently with \eqref{eq:nobalance}.

\noindent\emph{3) Completion bounds:}
Figure~\ref{fig:relaxed-validation}(c) compares the observed
$N_\eta$ with the explicit bound \eqref{eq:balancing-geometric}, the recursive bound \eqref{eq:balancing-recursive},
and the lower bound \eqref{eq:balancing-lower}.
For \eqref{eq:balancing-geometric}, we fix the admissible value
$\delta=\eta=10^{-3}<h=I_LT_s/C=0.021875$; it is not optimized.
The recursive bound is evaluated from \eqref{eq:spread-recursion} using the initial
spread and prescribed tolerance schedule, without fitting it to
the observed trajectory. Both upper bounds are independent of
$\lambda$ for this fixed pack and schedule.

In increasing order of $\rho$, the observed indices are
$(7,8,13,23,75)$ for $\lambda=0$ and $(9,9,13,23,75)$ for
$\lambda=3$. Bound \eqref{eq:balancing-geometric} gives $(18,21,26,36,89)$ intervals,
whereas \eqref{eq:balancing-recursive} gives $(16,17,19,24,75)$.
The lower bound is seven intervals and is attained for
$\lambda=0$, $\rho=0.1$.
All ten trajectories satisfy both upper bounds and the lower bound.
The recursive bound is tighter in every tested case: its gap is one
interval at $\rho=0.7$, and it is attained at $\rho=0.9$ for both
regularization weights. At the latter setting, the scalar spread
envelope falls below $h$ before the tolerance reaches $\eta$, so
the tolerance schedule determines the certified completion index. Multiplying any index by $T_s=3$ minutes gives the
corresponding sampled time.

\subsection{Four-Controller Comparison}
\label{subsec:4controller}

\begin{figure*}[t]
 \centering
 \includegraphics[width=0.92\textwidth]{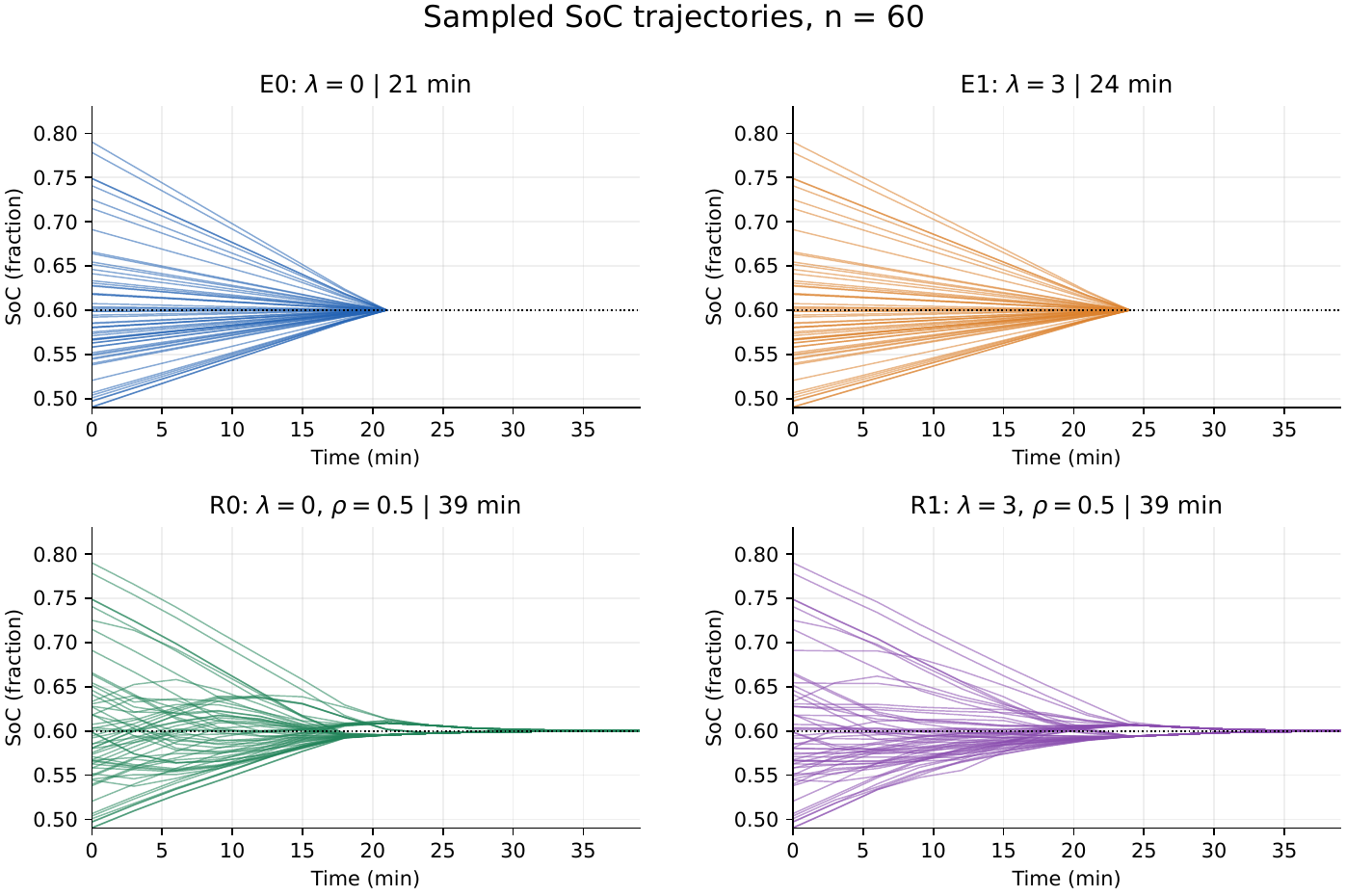}
 \caption{Sampled SOC trajectories for $n=60$ with $\Delta_0=0.30$ and $\eta=10^{-3}$. E0 and R0 use fixed $\lambda=0$; E1 and R1 use fixed $\lambda=3$. Both relaxed controllers use fixed $\rho=0.5$. Lines connect successive sampled states through $x[N_\eta]$ for visual clarity; completion is evaluated at sampling instants.}
 \label{fig:num_soc}
\end{figure*}

\begin{figure*}[t]
 \centering
 \includegraphics[width=0.92\textwidth]{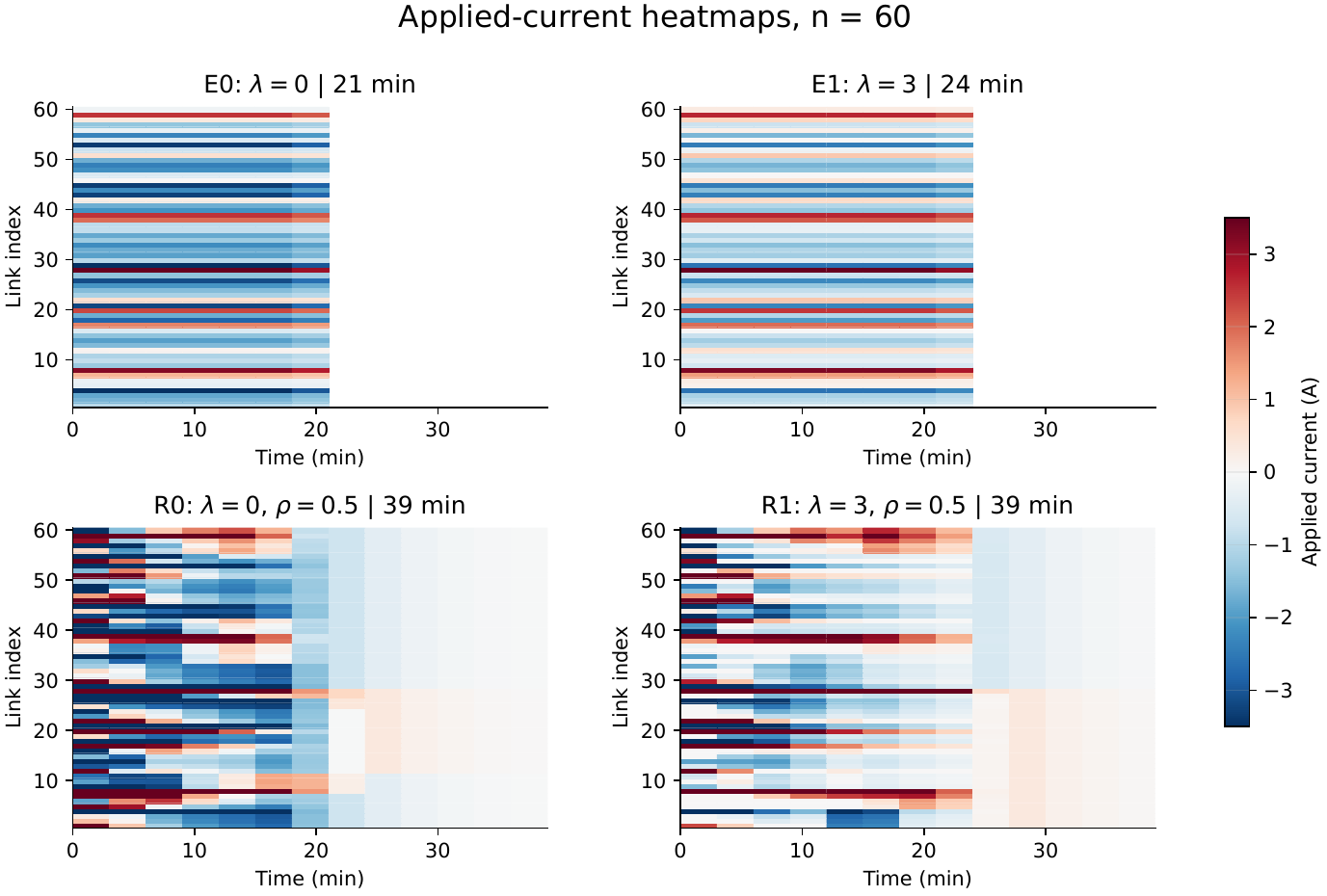}
 \caption{Full-interval applied link-current heatmaps corresponding to Fig.~\ref{fig:num_soc}. Currents are shown in amperes with the common range $[-3.5,3.5]$. E0/R0 use fixed $\lambda=0$ and E1/R1 use fixed $\lambda=3$; R0/R1 use fixed $\rho=0.5$. Every applied interval is shown in full; blank regions after sampled completion contain no additional data.}
 \label{fig:num_currents}
\end{figure*}

Figures~\ref{fig:num_soc} and~\ref{fig:num_currents} show the sampled SOC trajectories and applied-current heatmaps for $n=60$. All four controllers reach the prescribed target. E0 and E1 have sampled completion times of $21$ and $24$ minutes, respectively, whereas R0 and R1 both require $39$ minutes when $\rho=0.5$. The mean SOC remains $0.60$, and the state trajectories approach this common value. The SOC plots connect successive sampled states $x[0],\ldots,x[N_\eta]$; the heatmaps show all $N_\eta$ applied commands over complete intervals.

The current heatmaps reveal differences that are less apparent from the SOC trajectories alone. The time-averaged inactive-link percentages are $0\%$, $1.667\%$, $0\%$, and $7.821\%$ for E0, E1, R0, and R1, respectively. Thus, adding regularization to the relaxed controller increases inactivity by $7.821$ percentage points without increasing the measured completion time in this comparison. Relative to E1, R1 increases inactivity by $6.154$ percentage points at the cost of an additional $15$ minutes.

For the $60$-cell pack, E1's time-averaged inactivity of $1.667\%$ corresponds to one inactive link per sampling interval on average. This agrees with Proposition~\ref{prop:exact-sparsity-bound} when the cell SOCs are pairwise distinct. Relaxation gives R1 additional freedom to deactivate links, increasing the measured inactivity to \(7.821\%\). Nevertheless, the zero measured inactivity of R0 shows that relaxation alone does not ensure a sparse selected optimizer. The combination of relaxation and regularization is responsible for the increased inactivity observed here.

The longer closed-loop completion times of R0 and R1 do not contradict Remark~\ref{rem:objective-equality}. Such result compares optimal objective values at the same state, whereas $T_\eta$ measures the elapsed time along the entire implemented trajectory. The relaxed optimization permits a nonzero terminal residual, and the resulting sequence of held commands need not reach a fixed accuracy sooner than the exact controller. 

\subsection{Effect of Pack Size}\label{subsec:dimension}
Table~\ref{tab:num_dimension} compares physical sampled completion times across the three dimensions. The reference weights remain $\lambda=0$ for E0/R0 and $\lambda=3$ for E1/R1, while R0/R1 retain $\rho=0.5$. Accordingly, the regularized coefficient $\mu=\lambda/n$ equals $0.15$, $0.075$, and $0.05$ for $n=20$, 40, and 60, respectively.

\begin{table}[t]
 \caption{Sampled Completion Time $T_\eta$ in Minutes}
 \label{tab:num_dimension}
 \centering
 \begin{tabular}{c|rrrr}
 \hline
 $n$ & E0 & E1 & R0 & R1\\ \hline
 20 & 21 & 21 & 33 & 33\\
 40 & 21 & 27 & 36 & 36\\
 60 & 21 & 24 & 39 & 39\\ \hline
 \end{tabular}
 \par\smallskip
 \footnotesize E0/R0: $\lambda=0$; E1/R1: $\lambda=3$; R0/R1: $\rho=0.5$. All parameters are fixed within each run.
\end{table}

E0 requires exactly 21 minutes for all three pack sizes. This equal completion time across the tested dimensions is consistent with the homogeneous minimum-time structure in Proposition~\ref{prop:exact-tau} and the common initial SOC spread. In contrast, E1 exhibits no monotone trend with dimension: its completion time increases from $21$ to $27$ minutes and then decreases to $24$ minutes. At $n=20$, the reference regularization leaves the E0 completion time and measured inactivity unchanged. Hence, a positive regularization weight need not increase inactivity for every initial pack.

For the relaxed reference controllers R0 and R1, the completion time increases from $33$ to $39$ minutes over the tested dimensions. These results concern one fixed initial pack per dimension. Although the packs share their mean, spread, and distribution family, their samples and ordering differ. The table therefore describes the tested instances and does not establish a general scaling law with $n$. Subsection~\ref{subsec:monte_carlo} extends this comparison to 100 randomly generated initial packs per dimension to assess the variability of these observations.

\subsection{Effects of the Decay Factor and Regularization}
Table~\ref{tab:reference-decay} compares the four controllers on the same
60-cell reference pack. The exact controllers provide fixed baselines
across all three decay factors. At $\rho=0.2$, R0 matches E0's completion
time of 21 minutes. R0 and R1 both require 39 minutes at $\rho=0.5$
and 108 minutes at $\rho=0.8$. Over the latter change, R1 inactivity
increases from $7.821\%$ to $43.009\%$, while R0 inactivity remains zero.

\begin{table}[t]
\centering
\caption{Sampled Completion Time and Link Inactivity by Decay Factor}
\label{tab:reference-decay}
\small
\begin{tabular}{lcrr}
\hline
Controller & $\rho$ & $T_\eta$ (min) & $P_{\mathrm{inact}}$ (\%) \\
\hline
E0 & --- & 21 & 0 \\
E1 & --- & 24 & 1.667 \\
\hline
R0 & 0.2 &  21 & 0 \\
R0 & 0.5 &  39 & 0 \\
R0 & 0.8 & 108 & 0 \\
R1 & 0.2 &  27 & 6.852 \\
R1 & 0.5 &  39 & 7.821 \\
R1 & 0.8 & 108 & 43.009 \\
\hline
\end{tabular}
\par\smallskip
{\footnotesize
60-cell reference pack, $\eta=10^{-3}$.
E0 and E1 are independent of $\rho$.\par}
\end{table}

\begin{figure}[t]
 \centering
 \includegraphics[width=\linewidth]{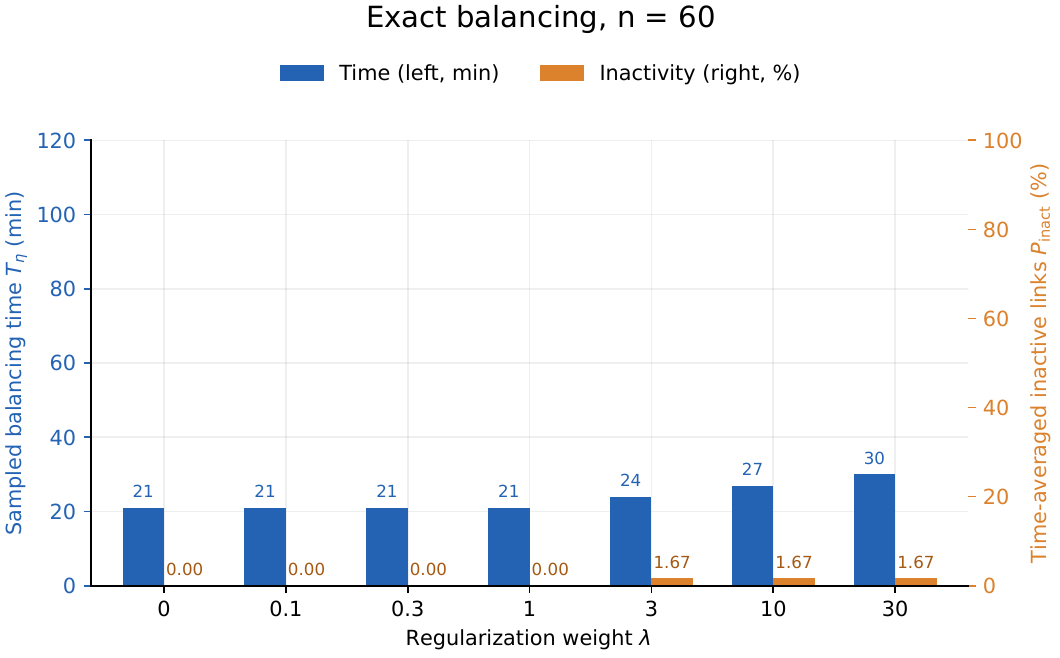}
 \caption{Exact balancing, with $n=60$.
Sampled balancing time $T_\eta=N_\eta T_s$
(blue bars, left axis) and time-averaged inactive-link
percentage (orange bars, right axis) versus $\lambda$.
Each $\lambda$ is fixed throughout its run.}
\label{fig:lambda_exact}
\end{figure}

\begin{figure}[t]
 \centering
 \includegraphics[width=\linewidth]{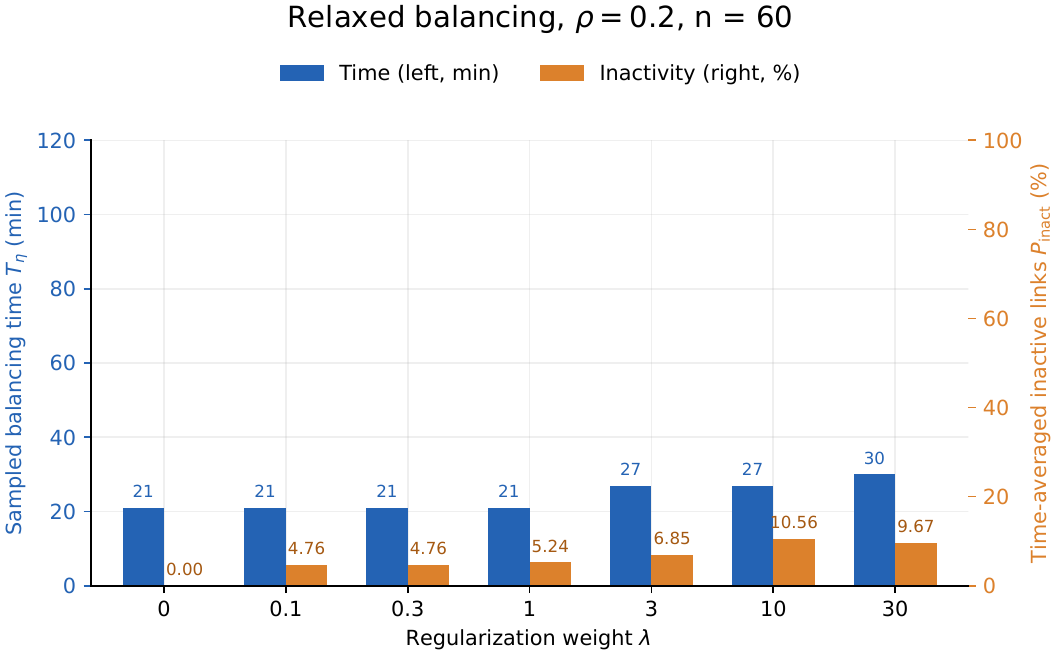}
 \caption{Relaxed balancing with fixed $\rho=0.2$ and $n=60$.
Sampled balancing time $T_\eta$ (blue bars, left axis)
and time-averaged inactive-link percentage
(orange bars, right axis) versus $\lambda$.}
\label{fig:lambda_rho02}
\end{figure}

\begin{figure}[t]
 \centering
 \includegraphics[width=\linewidth]{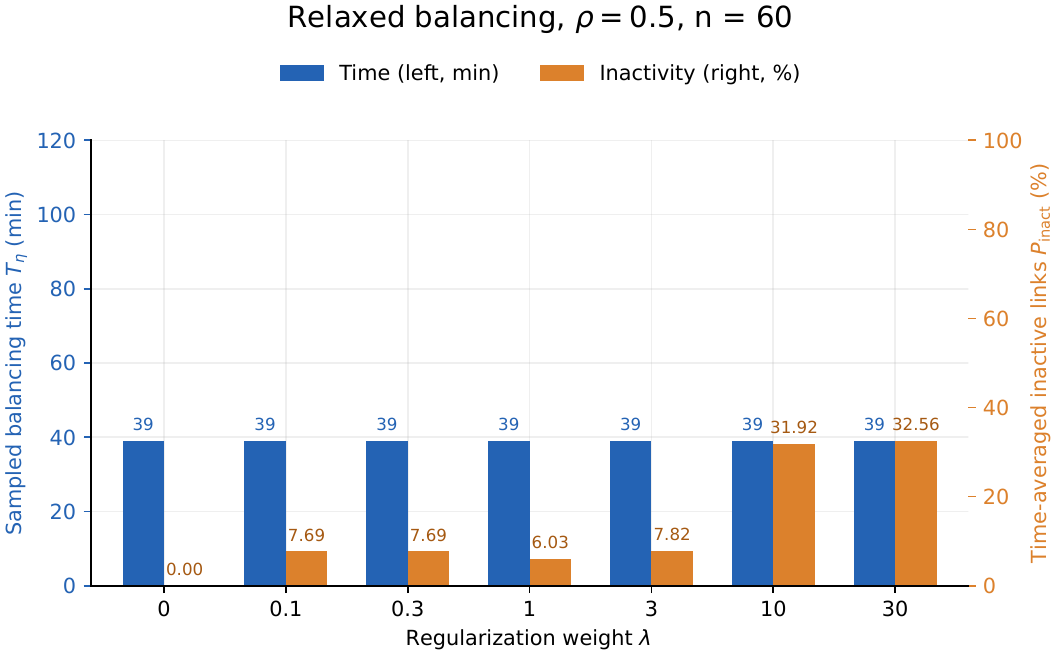}
 \caption{Relaxed balancing with fixed $\rho=0.5$ and $n=60$.
Sampled balancing time $T_\eta$ (blue bars, left axis)
and time-averaged inactive-link percentage
(orange bars, right axis) versus $\lambda$.}
\label{fig:lambda_rho05}
\end{figure}

\begin{figure}[t]
 \centering
 \includegraphics[width=\linewidth]{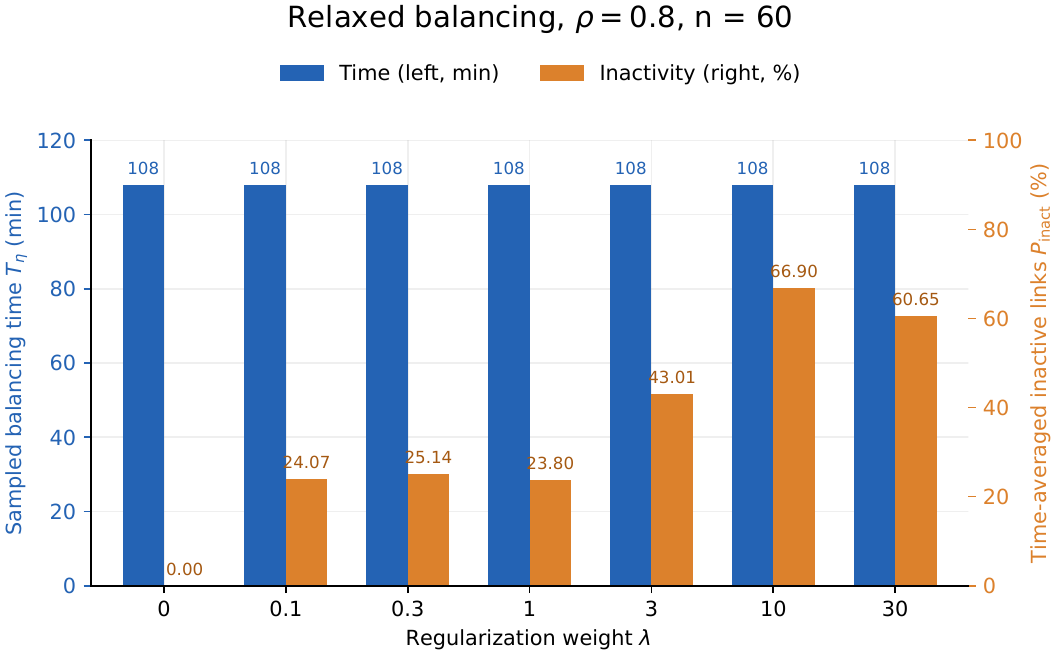}
 \caption{Relaxed balancing with fixed $\rho=0.8$ and $n=60$.
Sampled balancing time $T_\eta$ (blue bars, left axis)
and time-averaged inactive-link percentage
(orange bars, right axis) versus $\lambda$.}
\label{fig:lambda_rho08}
\end{figure}

As demonstrated by Figures~\ref{fig:lambda_exact}--\ref{fig:lambda_rho08}, additional simulations over $\lambda~\in~\{0, 0.1, 0.3, 1, 3, 10, 30\}$ further illustrate the interaction between regularization strength and feasible-set geometry. For $n=60$, the exact formulation has zero reported inactivity for $\lambda\leq1$, and $1.667\%$ for $\lambda\in\{3,10,30\}$, even as its completion time increases to $30$ minutes at $\lambda=30$. With fixed $\rho=0.5$, the relaxed formulation instead attains $31.923\%$ and $32.564\%$ inactivity at $\lambda=10$ and 30, respectively, while retaining a completion time of $39$ minutes. Each of these values is obtained with its indicated weight fixed throughout the run.

Inactivity is not uniformly monotone in the regularization weight. For example, with $n=60$ and fixed $\rho=0.8$, increasing $\lambda$ from 10 to 30 changes inactivity from $66.898\%$ to $60.648\%$. The objective penalizes the command's $\ell_1$ norm rather than directly optimizing the time-averaged number of zero commands. Thus, stronger regularization should not be interpreted as a guarantee of a larger measured inactivity percentage.

\subsection{Monte Carlo Evaluation}
\label{subsec:monte_carlo}

To assess the variability of the preceding comparisons, we generate 100 initial packs for each $n\in\{20,40,60\}$ using the same skewed initialization procedure. Each realization has mean SOC $0.60$ and initial spread $\Delta_0=0.30$. At a fixed dimension, all controllers and decay factors are evaluated on the same ordered initial vectors, enabling paired comparisons. Initial packs at different dimensions are generated independently. We retain $T_s=180\,\mathrm{s}$, $\eta=10^{-3}$, and the sampled performance measures
\[
T_\eta=N_\eta T_s,
\qquad
P_{\mathrm{inact}}=\frac{100}{N_\eta}\sum_{k=0}^{N_\eta-1}s_k.
\]
E0 and R0 use fixed $\lambda=0$, whereas E1 and R1 use fixed $\lambda=3$; in each case $\mu=\lambda/n$. The pack-size study fixes $\rho=0.5$ for the relaxed controllers. The decay-factor study uses $n=60$ and $\rho\in\{0.2,0.5,0.8\}$, with the same exact-controller baselines. Accounting for configurations shared by the two studies, 1,600 distinct trajectories are simulated, and all reach the prescribed target. Each configuration has 100 Monte Carlo observations; repeated controller evaluations of the same initial vector are not treated as independent packs.

\subsubsection{Effect of pack size}
\begin{figure*}[t]
\centering
\includegraphics[width=0.98\textwidth]{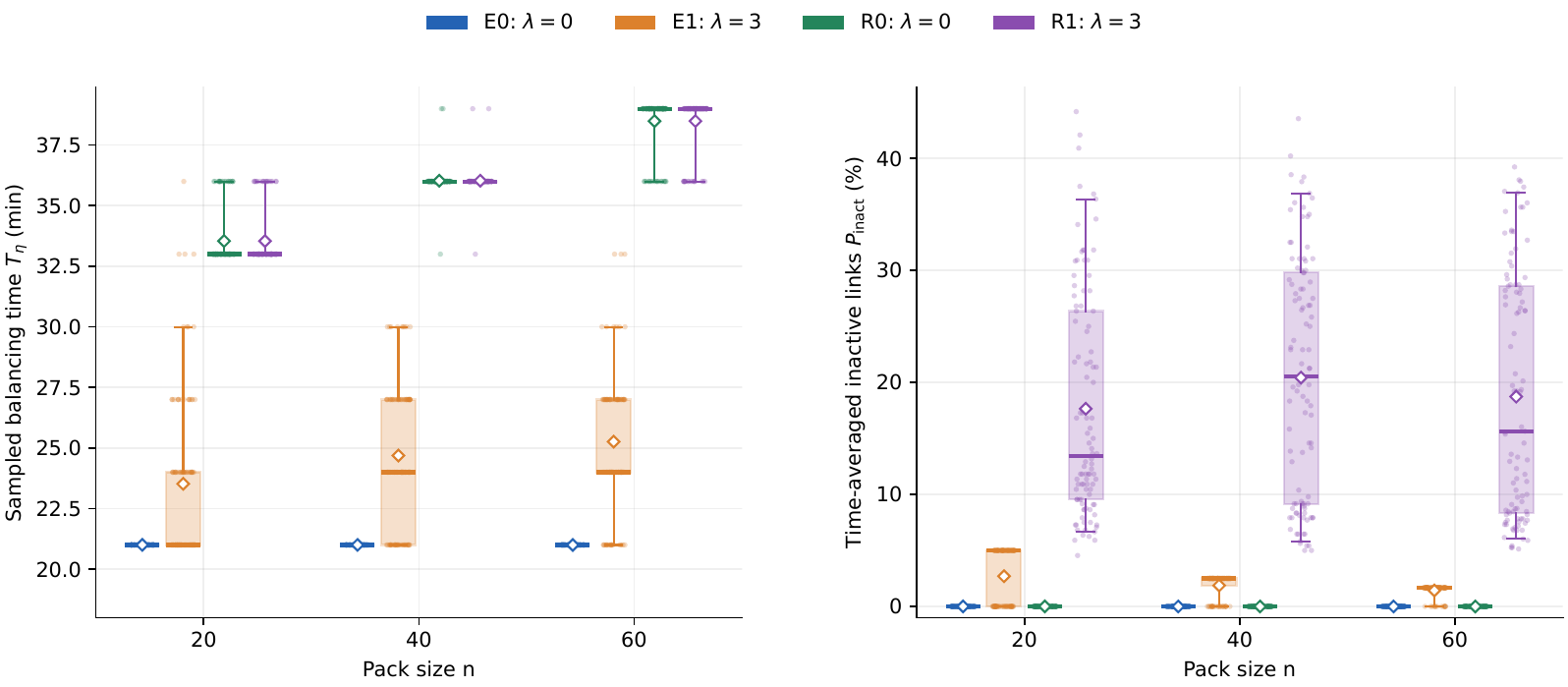}
\caption{Monte Carlo pack-size comparison with 100 initial packs per dimension. E0/R0 use fixed $\lambda=0$, E1/R1 use fixed $\lambda=3$, and the relaxed controllers use fixed $\rho=0.5$. Dots are individual observations with horizontal jitter only; boxes show the interquartile range, whiskers the 5th--95th percentiles, and diamonds the means.}
\label{fig:mc_pack_size}
\end{figure*}

Figure~\ref{fig:mc_pack_size} summarizes the distributions of balancing time and inactivity. E0 completes in 21 minutes for every realization at all three dimensions. The mean E1 completion times are 23.52, 24.69, and 25.26 minutes for $n=20$, 40, and 60, respectively. At $\rho = 0.5$, R0 and R1 achieve the same sampled balancing time for every tested initial pack. For both controllers, the mean completion time increases from 33.54 to 36.03 and 38.49 minutes as $n$ increases from 20 to 40 and 60, respectively. Thus, the increasing trend observed for the individual packs in Subsection~\ref{subsec:dimension} also appears in the Monte Carlo averages. 

Despite the equality in completion time, regularization substantially increases inactivity: R1 has mean inactive-link percentages of $17.65\%$, $20.43\%$, and $18.73\%$, whereas R0 has zero reported inactivity throughout these experiments. This further supports the benefit of adding regularization to the relaxed formulation.

The corresponding mean E1 inactivity decreases from $2.70\%$ to $1.88\%$ and $1.43\%$. This trend is consistent with the limited sparsity permitted by the exact-balancing constraint: the number of inactive links remains small, while the total number of links used to calculate the percentage increases. R1 inactivity exhibits substantial variation among initial packs and no monotone trend with dimension. For $n=60$, R1 exceeds E1 inactivity in all 100 paired realizations, with a mean gain of 17.29 percentage points and a mean additional completion time of 13.23 minutes. Percentile-bootstrap 95\% confidence intervals for these paired mean differences are $[15.16,19.42]$ percentage points and $[12.54,13.92]$ minutes, respectively. These intervals use 10,000 resamples of the 100 pack identities, preserving the controller pairing. The observed dimension trends pertain to the specified initialization model and are not general scaling laws.

\subsubsection{Effect of the decay factor}
Table~\ref{tab:mc-decay} summarizes the results for the same 100
randomly generated 60-cell packs. The bracketed values are the empirical
2.5th and 97.5th percentiles across packs. R0 and R1 have the same
completion index for every paired pack at $\rho=0.5$ and $0.8$.
R0 has zero reported inactivity throughout, while mean R1 inactivity
increases from $6.22\%$ at $\rho=0.2$ to $49.86\%$ at $\rho=0.8$.

\begin{table}[t]
\centering
\caption{Monte Carlo Completion Time and Link Inactivity by Decay Factor}
\label{tab:mc-decay}
\small
\setlength{\tabcolsep}{3pt}
\begin{tabular}{lcll}
\hline
Controller & $\rho$ & $T_\eta$ (min) & $P_{\mathrm{inact}}$ (\%) \\
\hline
E0 & --- & $21.00\ [21,21]$ & $0\ [0,0]$ \\
E1 & --- & $25.26\ [21,31.6]$ & $1.43\ [0,1.67]$ \\
\hline
R0 & 0.2 & $21.00\ [21,21]$ & $0\ [0,0]$ \\
R0 & 0.5 & $38.49\ [36,39]$ & $0\ [0,0]$ \\
R0 & 0.8 & $108.33\ [105,111]$ & $0\ [0,0]$ \\
R1 & 0.2 & $26.25\ [21,31.6]$ & $6.22\ [4.65,8.65]$ \\
R1 & 0.5 & $38.49\ [36,39]$ & $18.73\ [5.33,37.71]$ \\
R1 & 0.8 & $108.33\ [105,111]$ & $49.86\ [28.96,72.97]$ \\
\hline
\end{tabular}
\par\smallskip
{\footnotesize
Each controller was tested on the same 100 60-cell packs with
$\eta=10^{-3}$. Entries give the mean, with the 2.5-th and 97.5-th
percentiles across packs in brackets.\par}
\end{table}



For R1, increasing $\rho$ from 0.5 to 0.8 raises mean inactivity by 31.13 percentage points while adding 69.84 minutes. The paired bootstrap 95\% confidence intervals are $[28.62,33.62]$ percentage points and $[69.57,70.11]$ minutes. Both quantities increase in every tested pack. Increasing $\rho$ from 0.2 to 0.5 produces a positive mean inactivity gain, but inactivity decreases in two of the 100 realizations. Thus, an increasing ensemble mean does not imply monotonicity for every individual pack.

The Monte Carlo results also quantify the limitations of a single representative trajectory. For example, at $n=60$ and $\rho=0.5$, the earlier reference pack has R1 inactivity of $7.82\%$, whereas the Monte Carlo mean is $18.73\%$ and the empirical central 95\% range is approximately $[5.33\%,37.71\%]$. The larger ensemble therefore supports the observed inactivity--delay tradeoff while revealing substantial input-dependent variability. 

\section{Conclusion}\label{sec:conclusion}
This paper investigated sparsity-promoting model predictive control (MPC) for redistributive battery cell balancing. We showed that, although $\ell_1$-regularization preserves finite-time exact balancing, the restrictive structure of the exact balancing constraint substantially limits the achievable sparsity. Relaxing this constraint provides greater flexibility to deactivate balancing links while maintaining a prescribed balancing accuracy. Our analysis further characterized the convergence properties of the relaxed formulation and established explicit bounds on the time and sampling steps required to achieve approximate balancing.

Numerical studies involving battery packs of 20, 40, and 60 cells, including paired Monte Carlo simulations, demonstrated that combining relaxation with $\ell_1$-regularization can substantially increase the fraction of inactive balancing links. However, these improvements may come at the expense of longer balancing times, particularly when the relaxation tolerance decreases slowly. The results highlight the trade-off between sparsity and balancing speed, suggesting that the regularization parameter and relaxation schedule should be selected jointly to achieve the desired balance between converter utilization and balancing performance. Future work will focus on developing adaptive strategies for selecting these parameters and incorporating converter losses and switching effects to assess the energy-efficiency benefits of sparsity-promoting balancing. We also plan to validate the proposed controllers on hardware by measuring balancing time, link currents, and converter losses.

\balance
\bibliographystyle{IEEEtran}
\bibliography{refs}

\end{document}